\documentclass[
    twocolumn, 
    amsmath,
    amssymb,
    aps,
    prl,
    showkeys,
    showpacs,
    floatfix,
    superscriptaddress,
    preprintnumbers] {revtex4-2}
\usepackage[pdftex, dvipsnames]{xcolor}
\usepackage{hyperref}
\usepackage{graphicx}% Include figure files
\usepackage{dcolumn}% Align table columns on decimal point
\usepackage{bbm}% bold math
\usepackage{tikz}
\usepackage{xargs}
\usepackage{lipsum}
\usepackage{soul}
\usepackage{booktabs}
\usepackage{comment}
\usepackage{braket}
\usepackage{slashed}
\usepackage{placeins}
\usetikzlibrary{calc}
\usetikzlibrary{arrows.meta}
\usetikzlibrary{backgrounds}
\usetikzlibrary{intersections}
\usetikzlibrary{fit}
\usetikzlibrary{arrows.meta}
\usetikzlibrary{matrix}
\usetikzlibrary{shapes}
\usetikzlibrary{3d}
\pgfdeclarelayer{background}
\pgfdeclarelayer{middle}
\pgfdeclarelayer{foreground}
\pgfsetlayers{background,middle,main,foreground}
\usepackage[colorinlistoftodos,prependcaption,textsize=tiny]{todonotes}

\usepackage[normalem]{ulem}  % sout // Wb,Dec21,26

\newcommand{\bcal}[1]{\boldsymbol{\mathcal{#1}}}

\newcommand{\barcal}[1]{\overline{\mathcal{#1}}}

\newcommand{\bs}[1]{\boldsymbol{#1}}

\newcommandx{\unsure}[2][1=]{\todo[linecolor=red,backgroundcolor=red!25,bordercolor=red,#1]{#2}}
\newcommandx{\change}[2][1=]{\todo[linecolor=blue,backgroundcolor=blue!25,bordercolor=blue,#1]{#2}}
\newcommandx{\info}[2][1=]{\todo[linecolor=OliveGreen,backgroundcolor=OliveGreen!25,bordercolor=OliveGreen,#1]{#2}}
\newcommandx{\improvement}[2][1=]{\todo[linecolor=Plum,backgroundcolor=Plum!25,bordercolor=Plum,#1]{#2}}
\newcommandx{\thiswillnotshow}[2][1=]{\todo[disable,#1]{#2}}

\definecolor{mplMaroon}{HTML}{800000}      % Matplotlib 'maroon'
\definecolor{mplForestGreen}{HTML}{228B22} % Matplotlib 'forestgreen'
\definecolor{mplPurple}{HTML}{800080}      % Matplotlib 'purple'

\newcommand{\insfigjpg}[3]{\begin{figure}[htbp] \centering \includegraphics[scale=#2]{paperfig/#1.jpg} \caption{#3} \label{fig:#1} \end{figure}}

\begin{document}

\title{Symmetry-Enhanced Detection of Entanglement in Quantum Spin Systems}
\author{Fei Yan}
\author{Andreas Weichselbaum}
\author{Lazar Kish}
\author{Igor Zaliznyak}
\author{Robert Konik}
\affiliation{Condensed Matter Physics and Materials Science Department, Brookhaven National Laboratory, Upton, New York 11973, USA}
\begin{abstract}
Entanglement depth measures how many microscopic degrees of freedom must be entangled together to account for quantum correlations. The quantum Fisher information (QFI) provides one of the few experimentally available routes from a measured response to a witness of entanglement depth. In this letter, we focus on ways to improve the QFI bounds on entanglement depth by imposing the symmetries that are known to be already present in the system, such as the $SU(2)$ symmetry or $U(1)$ symmetry. To certify entanglement depth at zero temperature, we consider QFI bounds for pure states carrying a definite representation of the symmetry. At wave vector $k=\pi$, the $SU(2)$-singlet bound on QFI density to detect depth-($L$+1) in spin-$1/2$ systems is reduced from the conventional result of $L$ to $(L+4)/3$, turning a depth-6 witness into a depth-12 witness in a representative example. Moreover the symmetry-informed bounds allow one to use a much wider range of a measured spectral function, where the small-$k$ region in which the spin response is weakest can provide large estimates on the material's entanglement depth. To certify entanglement depth at finite temperature, we further develop bounds for $SU(2)$-symmetric or $U(1)$-symmetric mixed-states. Applying the $U(1)$-constrained bound to the quasi-1D quantum magnet YbAlO$_3$ below its magnetic transition temperature, we certify a consecutive depth of 4 while the standard bound only certifies the trivial depth of 1.  

\end{abstract}
\maketitle

\noindent{\bf Introduction:} Entanglement depth, measuring how many microscopic degrees of freedom must be entangled together to account for quantum correlations, characterizes the multipartite structure in a quantum state. Highly entangled states serve as a central resource for quantum-enhanced metrology, sensing, communication, and computation, while in condensed matter physics they are implicated in fluctuating magnets, fractionalized excitations, and quantum spin liquids \cite{Horodecki2009,GuhneToth2009,Giovannetti2011,Degen2017,ChitambarGour2019,LaurellReview2025}. Yet detecting such entanglement in real materials remains difficult. The Hilbert spaces are enormous, local control is limited, and most tools developed for synthetic few-body platforms do not translate directly to neutron, X-ray, or thermodynamic probes \cite{Cramer2011, LaurellReview2025}. Quantum magnets are therefore both a natural arena and a demanding test case: their entanglement is expected to be extensive in strongly fluctuating regimes, but the experiment sees it only indirectly through collective response functions.

The quantum Fisher information (QFI) provides one of the few experimentally grounded routes from a measured response to an entanglement depth witness.  For a density matrix \(\rho\) and Hermitian operator $\mathcal{O}$, $F_Q(\rho,\mathcal{O})$ quantifies the sensitivity of \(\rho\) to the unitary rotation generated by $\mathcal{O}$, and bounds on this sensitivity imply bounds on the entanglement depth \cite{Helstrom1969,BraunsteinCaves1994,PezzeSmerzi2009,Hyllus2012,Toth2012}.  The key observation for quantum materials is that, for a thermal Gibbs state, the QFI of the Hermitian operator $\mathcal{O}$ is determined by a thermally weighted integral of the dissipative response,
\begin{equation}
    F_Q(\rho,\mathcal{O})
    =\frac{4}{\pi}\int_0^\infty d\omega\,
    \tanh\!\left(\frac{\omega}{2k_B T}\right)
    \chi''_{\mathcal{O}\mathcal{O}}(\omega,T),
    \label{eq:qfi-susceptibility-intro}
\end{equation}
where $\chi''_{\mathcal{O}\mathcal{O}}(\omega,T)$ is the imaginary, dissipative part of the dynamic susceptibility in the state $\rho$ with respect to $\mathcal{O}$ \cite{Hauke2016}.  For magnetic insulators, choosing 
\begin{equation}
    \mathcal{O}_e^\mu(\bs{k})
    =\sum_j e^{i\bs{k} \cdot \mathbf r_j} S_j^{\mu}~,~\mu=x,y,z
\end{equation}
connects the QFI directly to the dynamical spin structure factor measured by inelastic neutron scattering. Here the QFI for $\mathcal{O}^\mu_e(\bs{k})$ is given by $F_Q(\rho,\mathcal{O}^\mu_c(\bs{k}))+F_Q(\rho,\mathcal{O}^\mu_s(\bs{k}))$, where $\mathcal{O}^\mu_{c}(\bs{k})=\sum_j \text{cos}(\bs{k}\cdot\bs{r}_j)S_j^\mu$ and $\mathcal{O}^\mu_{s}(\bs{k})=\sum_j \text{sin}(\bs{k}\cdot\bs{r}_j)S_j^\mu$. This idea has enabled experimental estimates of entanglement in several quantum magnets, including quasi-one-dimensional antiferromagnets and field-tuned spin chains \cite{Scheie2021,Mathew2020,Laurell2021,ScheieTutorial2025}.  It also complements earlier witnesses based on magnetic susceptibility, heat capacity, and equal-time correlations \cite{Ghosh2003,Brukner2006,Stone2007,Christensen2007,Sahling2015}, and has become a central thread in the broader program of extracting quantum information from spectroscopy \cite{LaurellReview2025}.

The practical bottleneck is not only the measurement of \(F_Q\), but the bound it must exceed to certify entanglement depth.  The standard entanglement-depth criterion compares the measured QFI with the largest QFI attainable by an $L$-producible state, i.e. a state factorizable into blocks containing no more than $L$ sites.  In terms of the QFI density, \(f_Q \equiv F_Q/N_T\) where $N_T$ is the total system size, 
one says schematically that \(f_Q\) exceeding an \(L\)-dependent threshold certifies at least \((L+1)\)-partite entanglement, with the precise coefficient in the threshold fixed by the local spin and the generator $\mathcal{O}$ \cite{Hyllus2012,Toth2012,Hauke2016}.  These criteria are rigorous and model independent, which is exactly their virtue.  But they are also deliberately agnostic: the optimizing $L$-producible states are allowed to violate symmetries that the quantum state is known to obey.  As a result, the benchmark may be set by highly polarized or otherwise symmetry-forbidden states rather than by states in the physical sector probed by the experiment. This looseness helps explain a recurring empirical tension.  QFI extracted from neutron spectra is robust enough to detect entanglement, but the certified entanglement depth is often modest even in systems whose magnetic correlations extend over many lattice spacings \cite{Scheie2021,Laurell2021,LambertSorensen2019,ScheieKYbSe2024}.

Here we show that these bounds can be sharpened, sometimes substantially, by imposing the symmetries that are already known to be present. For pure states, instead of comparing measured QFI to the maximum over all $L$-producible states, we compute
\begin{equation}
F_Q^{L,\text{max}}(|\psi\rangle,\mathcal{O})\big|_{V}=\underset{|\psi\rangle\in \mathcal{P}_L \cap V}{\text{max}}F_Q(|\psi\rangle,\mathcal{O})~,
\end{equation}
where \(\mathcal P_L\) denotes the set of \(L\)-producible states and $V$ denotes a symmetry sector such as the SU(2)-singlet sector $V_{\underline{0}}$, or sector with a fixed total magnetization.  Since \(\mathcal P_L\cap V\subseteq \mathcal P_L\), the symmetry-resolved threshold is never larger than the conventional one, and can be much smaller. Here we develop this program for spin-\(1/2\) quasi-1D quantum magnets. As we will show, at the antiferromagnetic (AF) wave vector $k=\pi$, the SU(2)-singlet bound on the QFI to detect depth-$(L+1)$ is reduced from the conventional leading-order form of $LN_T$ to $N_T(L+4)/3$, turning, in a representative case, a 6-partite witness into a 12-partite one. At generic wave vector $k$, we impose an additional assumption that the entangled spin blocks consist of consecutive sites along the chain, which is sensible for quantum materials with nearest-neighbor interactions. The symmetry-resolved bounds change the momentum dependence of what can be certified: in the small-$k$ regime, where the spin spectral weight is weakest, the inferred consecutive entanglement depth can grow as $k^{-1/3}$ for $k\gg 1/N_T$.  

In addition to the results on pure states, which are applicable to entanglement depth certification at zero temperature, we also work out QFI bounds for mixed-states that are invariant under $SU(2)$ symmetry or $U(1)$ symmetry. Applying the $U(1)$-constrained mixed-state QFI bound to the quasi-1D quantum magnet YbAlO$_3$ below its magnetic transition temperature, we certify a consecutive depth of at least 4, while the standard QFI bound can only certify the trivial entanglement depth of 1.  

\noindent{\bf Detecting entanglement in SU(2)-symmetric AF spin-1/2 chains at zero temperature:} To showcase the power of $SU(2)$ symmetries, we first consider the case where the witness operator is the staggered magnetization $\mathcal{O}_e^z(\pi):=\sum_j (-1)^j S_j^z$. The maximization of QFI essentially reduces to a problem involving two big
spins, one supported on the even sub-lattice and the other on the odd sub-lattice. Restricting to the space of pure states that are $SU(2)$ singlets, denoted as $V_{\underline{0}}$, the maximal QFI for $\mathcal{O}_e^z(\pi)$ over an entangled spin block with $L$ (even) sites is given by (see Section \ref{sec:SMspinblock} of Supplemental Material (SM))
\begin{align}
F_Q^{L,\text{max}}
(|\psi\rangle,\mathcal{O}_e^z(\pi))\big|_{V_{\underline{0}}}=\frac{1}{3}L (L+4)~.
\end{align}

Now we consider a pure state $|\psi\rangle=\otimes_b |\psi_{b}\rangle$ on a thermodynamically large chain with $N_T$ sites, where each $|\psi_b\rangle$ lives on a block of at most $L$ sites that are not necessarily consecutive to each other.
We then arrive at the following bound
$\mathcal{B}^{\text{SU(2)}}_{N_T,L}(\pi|\underline{0})$ on the QFI density at $k=\pi$
for even depth-$L$ pure states that are singlets under the global $SU(2)$ symmetry,
\begin{eqnarray}
f_Q(\pi)&\leq& \mathcal{B}^{\text{SU}(2)}_{N_T,L}(\pi|\underline{0})=\frac{L+4}{3}-\frac{r(L-r)}{3N_T}~, 
\label{eq:fQ:SU2} % AW
\end{eqnarray}
where $r:= N_T$ mod $L$. Notice that for $L>2$, this bound is smaller, and for large $L$ much smaller, than the standard bound of $f_Q\leq L$ without symmetry considerations. 

\begin{figure*}[t!]
  \includegraphics[
    width=0.95\textwidth
  ]{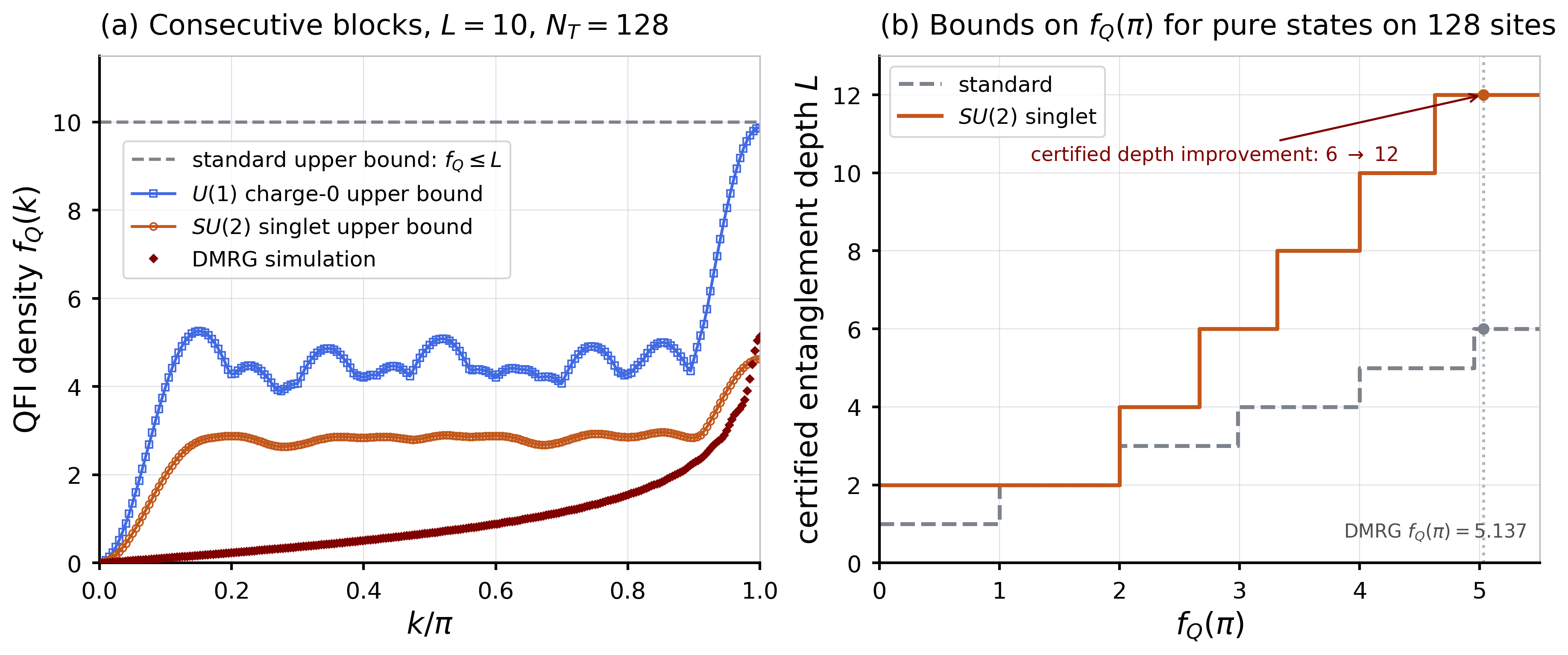}
  \caption{(a). The three upper bounds on the QFI density $f_Q$ for consecutive depth-10 pure states on a 128-site spin-$1/2$ chain: the standard upper bound $f_Q\leq 10$, the upper bound $\mathcal{B}^{\text{U(1)}}_{N_T,L}(k|0)$ for $U(1)$ charge-zero pure states, the upper bound $\mathcal{B}^{\text{SU(2)}}_{N_T,L}(k|\underline{0})$ for $SU(2)$ singlet states, compared with DMRG simulation of $f_Q(k)$ for the AF Heisenberg model at zero temperature. The symmetry-informed upper bounds are lower than the standard bound without symmetry considerations, improving the entanglement depth certification. (b). Comparison between the standard and the $SU(2)$ singlet upper bound on $f_Q(\pi)$ in Eqn.\,\eqref{eq:fQ:SU2} to certify entanglement depth without the assumption of consecutive blocks. Using the standard bound, the DMRG result $f_Q(\pi)=5.137$ certifies at least depth-6 entanglement, while the symmetry-improved bound detects at least depth 12.}
  \label{fig:pure-summary}
\end{figure*}

At a generic wave vector, imposing the assumption that entangled spin blocks consist of consecutive sites, we obtain refined upper bound on the QFI for $\mathcal{O}^z_e(k):=\sum_j\text{e}^{\text{i}kj}S_j^z$, where the non-trivial $k$-dependence provides additional power to detect entanglement. For $SU(2)$ singlet pure states, at $k=\pi/2$ similar spin-block argument yields $F_Q^{\text{max}}
(|\psi\rangle,\mathcal{O}_e^z(\pi/2))|_{V_{\underline{0}}}=\frac{1}{6}L (L+8)$ for $L$ divisible by 4. More generally, we utilize techniques in representation theory to find the upper bound. Concretely, for the singlet space $V_{\underline{0}}$ we choose a basis where each singlet state is labeled by a Young Tableau with 2 rows of equal length. The computation of QFI for such states then boils down to finding the representation of the SWAP operator in this basis, where SWAP corresponds to exchanging boxes in the Young Tableau, see Section \ref{sec:SMYoungTableau} of SM. 

One particular advantage of our method is the enhanced ability to certify entanglement depth at small wave vectors. Concretely for singlet states supported on a $L$-site block, at small $k$, 
\begin{equation}
F_Q^{L,\text{max}}(|\psi\rangle,\mathcal{O}^z_e(k))\big|_{V_{\underline{0}}} =c_2(L) k^2 +O(k^4) ~,~ k\ll 1/L~,
\end{equation}
where $c_2(L)=\frac{1}{48}L^4(1+O(L^{-1}))$. 
For a thermodynamically large chain $N_T \gg L$,
we can certify that a state has at least consecutive depth $(L+1)$ if the QFI density $f_Q > c_2(L) L^{-1} k^2$ for $1/N_T\ll k\ll 1/L$. This quadratic behavior in $k$ is advantageous for certifying entanglement in systems with gapless modes at long wavelengths, with an example being the Heisenberg chain. In such systems, the QFI density $f_Q \sim \alpha |k|$ for $k\gg 1/N_T$ \cite{Karbach2000}. The system is then at least ($L+1$)-partite entangled if $\alpha>c_2(L)L^{-1} k$ for some small $k\gg 1/N_T$. 

We now apply the upper bound $\mathcal{B}^{\text{SU(2)}}_{N_T,L}(k|\underline{0})$ to the AF spin-$1/2$ Heisenberg chain with even length, which at zero temperature hosts a $SU(2)$ singlet pure state. In Fig.\,\ref{fig:pure-summary}, we compare 
the QFI density $f_Q(k)$ in the ground state of an 
AF Heisenberg chain 
of length $N_T=128$ obtained from DMRG to
both the standard and the $SU(2)$ singlet upper bound.
While the standard upper bound $f_Q\leq L$ certifies
entanglement depth of at least $6$, 
the symmetry-improved bound  in Eqn.\,\eqref{eq:fQ:SU2} certifies an entanglement depth of at least $12$.  

\noindent{\bf Detecting entanglement in SU(2)-symmetric AF spin-1/2 chains at finite temperature:} To detect entanglement at finite-temperature, we extend our method to mixed-states with a generalized QFI upper bound. Consider an $SU(2)$-invariant mixed-state $\rho$ with  entanglement depth $L$, defined as a convex mixture of pure states with each factorizing into entangled blocks consisting of at most $L$ sites. Concretely, 
\begin{equation}
\rho=\sum\limits_\nu w_\nu |\psi_\nu\rangle\langle\psi_\nu|~,~ \sum_\nu w_\nu=1~,
\end{equation}
where each pure state $|\psi_\nu\rangle$ has depth of at most $L$. Note that even though $\rho$ itself is $SU(2)$-invariant, each $|\psi_\nu\rangle$ in the pure-state ensemble does not need to carry a definite $SU(2)$ spin. The QFI upper bound needs additional input which quantifies the spin fluctuation and is measurable in experiments. Here we choose this input to be given by the density of the total magnetization variance, denoted as $\kappa$ and given by $\kappa := \text{Var}_{\rho} (M^z)/N_T$, where $M^z:=\sum_j S_j^z$. In particular, for a thermal Gibbs state at temperature $T$, $\kappa$ can be obtained from the magnetic susceptibility. 

In Section \ref{sec:SMSU2mixed} of SM, we develop a $\kappa$-dependent upper bound $\barcal{B}^{\text{SU(2)}}_{N_T,L}(k|\kappa)$ for $SU(2)$-invariant mixed-states with at most consecutive entanglement depth $L$, which reduces to the $SU(2)$ singlet pure-state QFI bound when $\kappa= 0$. At $k=\pi$, similar to the pure-state case, we can derive an upper bound for the QFI density without making the additional assumption of consecutive entangled blocks. Concretely, for $SU(2)$-invariant mixed-states with entanglement depth $L$, the QFI density $f_Q(\pi)\leq (L+4)/3$. 

\begin{figure*}[t!]
  \includegraphics[
    width=\textwidth
  ]{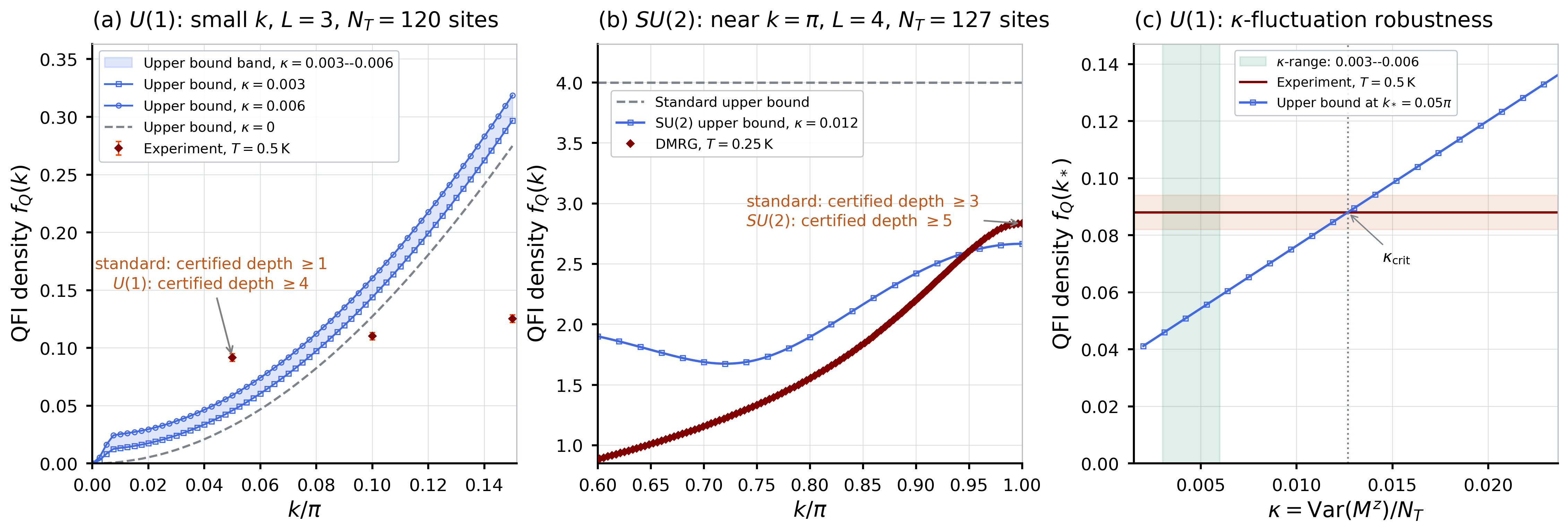}
  \caption{
    (a). The upper bound $\barcal{B}^{\text{U(1)}}_{N_T=120, L}(k|\bar{m}=0,\kappa)$ for consecutive depth $\leq$ 3  $U(1)$-invariant mixed-states, with $\kappa=0.003$-$0.006$, in comparison with INS experiment on YbAlO$_3$ at temperature $T=0.5$K, where the certified consecutive depth is improved from 1 (standard bound) to 4. (b). The upper bound $\barcal{B}^{\text{SU(2)}}_{N_T=127, L}(k|\kappa)$ for consecutive depth $\leq$ 4  $SU(2)$-invariant mixed-states, with $\kappa=0.012$, in comparison with DMRG simulation of the AF Heisenberg chain at temperature $T=0.25$K. Using the bound at $k=\pi$, the certified entanglement depth (without the assumption of consecutive blocks) is improved from 3 (standard bound) to 5. (c). The robustness of $\barcal{B}^{\text{U(1)}}_{N_T=120, L=3}(k|\bar{m}=0,\kappa)$ in response to the change of $\kappa$. For $\kappa<\kappa_{\text{crit}}\sim0.0127$, the INS data point at $k=0.05\pi$ detects a consecutive depth of at least 4.
  }
  \label{fig:mixed-summary}
\end{figure*}

We apply the mixed-state upper bound to the thermal state of AF Heisenberg chain. At zero external magnetic field, with nearest-neighbor coupling $J=0.21$meV and temperature $T=0.25{\rm K}\sim J/10$, % AW please double check
Ref. \cite{JohnstonPhysRevB.61.9558} obtained $\kappa\sim 0.012$. In Figure \ref{fig:mixed-summary}(b), we plotted the $k$-dependent upper bound on $f_Q$ for at most consecutive depth-$L=4$ $SU(2)$-invariant mixed-states on a chain of $N_T=127$ sites, with $\kappa=0.012$, in comparison with the DMRG simulation of the AF Heisenberg model at $T=0.25$K. Using our upper bound at $k=\pi$, the certified entanglement depth of the thermal state is improved from 3 (standard bound) to 5.

\noindent{\bf Detecting entanglement in U(1)-symmetric spin-1/2 chains:} We now work out the QFI bound in presence of the $U(1)$ symmetry generated by the total magnetization $M^z$. We first consider QFI for pure states with a definite magnetization $\text{M}$, relevant for entanglement detection at zero temperature. The maximization of $F_Q(|\psi\rangle,\mathcal{O}^z_e(k))$ for such states can be performed in a computational basis consisting of tensor-product states in the $S_j^z$-basis, where this problem is translated into finding the smallest enclosing circle for all the complex eigenvalues of $\mathcal{O}^z_e(k)$, see Section \ref{sec:SMU1pure} in SM. In particular, at the staggered magnetization point $k=\pi$, the maximal $F_Q(|\psi\rangle,\mathcal{O}^z_e(\pi))$ for a $L$-site entangled block in the magnetization charge-M sector is $(L-2|\text{M}|)^2$. At small $k$, the maximal QFI again grows quadratically in $k$, with coefficient $c_2(L,\text{M})=\left(L^2/4 - \text{M}^2\right)^2$. In Figure \ref{fig:pure-summary}(a), we plotted the upper bound on $f_Q$ for $U(1)$ charge-zero pure states on a 128-site chain. Even though the bound at $k=\pi$ doesn't offer improvement over the standard bound, for $k<\pi$ and in particular at small-$k$, the symmetry-improved bound offers advantages in depth certification. 

For $U(1)$-invariant mixed-states on a $N_T$-site spin-$1/2$ chain, given as input the averaged magnetization per site $\bar{m}:=\langle M^z\rangle/N_T$ together with the density of the magnetization variance $\kappa$, in Section \ref{sec:SMU1mixed} we construct an upper bound $\barcal{B}^{\text{U(1)}}_{N_T,L}(k|\bar{m},\kappa)$ for mixed-states with at most consecutive depth $L$. When $\kappa = 0$, this upper bound reduces to the QFI density upper bound for pure states with a fixed total magnetization $N_T\bar{m}$.

We now apply the mixed-state upper bound to the Yb-based quasi-1D quantum magnet YbAlO$_3$ at temperature $T=0.5$K, below its magnetic transition temperature. The intrachain interaction between neighboring spins is dominated by AF exchange, while the interchain coupling is predominantly dipolar and effectively FM, resulting an effective 1d AF Heisenberg chain with staggered magnetic field \cite{Wu2019}. Importantly, this setup preserves the $U(1)$ magnetization symmetry. The corresponding thermal state has magnetization density $\bar{m}=0$. The charge fluctuation, characterized by the density of magnetization variance $\kappa$, can be extracted from $\partial \bar{m}/\partial B$ at zero external $B$-field. Digitization of the $T=0.5$K data in \cite{Wu2019} then gives an estimate of $\kappa\sim 0.003$-$0.006$. In Figure \ref{fig:mixed-summary}(a), for the range of $\kappa\in[0.003,0.006]$, we plotted the upper bounds $\barcal{B}^{\text{U(1)}}_{N_T=120,L=3}(k|\bar{m}=0,\kappa)$ for $U(1)$-invariant mixed-states with consecutive depth at most 3, and compared the bound with the QFI density computed from data of inelastic neutron scattering on YbAlO$_3$ at $T=0.5$K. Concretely, the QFI density is obtained using Eqn.\,\eqref{eq:qfi-susceptibility-intro} where $\chi''_{\mathcal{O}\mathcal{O}}$ is related via the fluctuation-dissipation theorem to the dynamical structure factor measured in the neutron scattering experiment that is predominantly sensitive to the $\langle S^z S^z\rangle$ correlation here. In particular, the data point at $k=0.05\pi$ exceeds the QFI density upper bounds, thereby detecting a consecutive depth of at least 4. The standard upper bound, on the other hand, could only certify the trivial entanglement depth of 1, even at $k=\pi$, see Section \ref{sec:SMU1mixed} in SM. In Figure \ref{fig:mixed-summary}(c), we plotted the upper bound at $k=0.05\pi$ with respect to varying $\kappa$, to probe the robustness of the depth-certification against the change of charge fluctuation. For $\kappa<\kappa_{\text{crit}}\sim 0.0127$, the data point at $k=0.05\pi$ detects a consecutive depth of at least 4. 

\noindent{\bf Conclusions:} In this work, we have improved the QFI bounds used to detect entanglement depth, by imposing constraints from the $SU(2)$ symmetry or $U(1)$ symmetry that is already present in quantum spin-$1/2$ systems. To detect entanglement depth at zero temperature, we maximized the QFI for pure states carrying a definite representation of the symmetry. At wave vector $k=\pi$, the $SU(2)$-singlet QFI density bound to detect entanglement depth-$(L+1)$ is reduced from the previous result of $L$ to $(L+4)/3$, which turns a depth-6 witness into a depth-12 one in a representative example. Additionally, the symmetry-informed bounds can provide large estimates of material's entanglement depth at the small wave vector region where the spin response is weakest. We further developed QFI bounds for $SU(2)$-symmetric or $U(1)$-symmetric mixed-states. Applying the $U(1)$-informed bound to the Yb-based quasi-1D quantum magnet YbAlO$_3$ below its magnetic transition temperature, we certified a consecutive depth of at least 4, while in comparison the standard QFI bound only certifies the trivial entanglement depth of 1. 

We have focused here on entanglement detection connected directly to neutron scattering spectroscopy.  However, the lessons that we draw are universal to all spectroscopies capable of detecting entanglement by QFI measurements, including resonant inelastic x-ray scatting \cite{ren, tenhuisen}, optical spectroscopy \cite{PhysRevA.104.042416}, and single particle probes \cite{Malla2024}. Symmetries, both abelian but in particular non-abelian, enhance entanglement detection, enabling detection of considerably deeper entanglement. Furthermore, accounting for symmetries opens up the entire spectrum as providing useful information about entanglement depth, breaking the simple connection between maximal spectral intensity and the detection of the largest entanglement depth.   

%a spectroscopy There are several future directions. First, our methods can be readily applied to spin-1 chains, which also have experimental realizations. Second, it should be straightforward to generalize the symmetry-informed bounds to additional symmetries such as the $SU(N)$ symmetry or the $Sp(2N)$ symmetry. Third, in this work we worked out the wave vector dependence of the symmetry-informed QFI bounds. It would be interesting to combine the bounds at different wave vectors, which could be more powerful in detecting entanglement depth.  

\noindent{\bf Acknowledgements:} This work was
supported by both the Division of Materials Sciences and Engineering, Office of Basic Energy Sciences, US Department of Energy under Contract No. DE-SC0012704. F.Y. thanks the Simons Center for Geometry and Physics at Stony Brook University for great hospitality during various stages of this work.

\clearpage
\onecolumngrid
\section{Supplemental Material}
\setcounter{secnumdepth}{2}
\subsection{QFI bound for $SU(2)$-invariant states from spin blocks}\label{sec:SMspinblock}

In this section we provide detailed derivations for the pure-state maximal QFI at special rational values of wave vectors for the plane-wave magnetization witness operator, 
\begin{align}\label{eqn:Ocosz}
\mathcal{O}^z_e(k):=\sum\limits_{j=1}^L \text{e}^{\text{i}kj}S_j^z~,
\end{align}
where we take $L$ to be even. In particular, at $k=\pi$, the witness operator reduces to the staggered magnetization,
\begin{align}
\mathcal{O}_e^z(\pi) : = M_B^z - M_A^z~,
\end{align}
where $A$ ($B$) is the sub-lattice consisting of all the odd (even) sites and $M_{A,B}^z$ is the total magnetization for the corresponding sub-lattice. Our goal is to maximize 
\begin{align}\label{eqn:QFIpurestate}
F_Q(|\psi\rangle,\mathcal{O}^z_e(k)) = 4 \left(\bigl\langle\psi\big| \left(\mathcal{O}^z_e(k)\right)^\dagger\mathcal{O}^z_e(k)\big|\psi\bigr\rangle~ - \big| \bigl\langle \psi\big|\mathcal{O}^z_e(k)\big|\psi\bigr\rangle\big|^2\right)
\end{align}
over the space $V_{\underline{0}}$ of all the states in the singlet representation of the $SU(2)$ symmetry. 

For such states $\bigl\langle\psi\big| \mathcal{O}^z_e(k)\big|\psi\bigr\rangle=0$ and we only need to consider maximizing the first term in Eqn.\,\eqref{eqn:QFIpurestate}. Moreover, due to the $SU(2)$ invariance, we have
\begin{align}
\bigl\langle (\mathcal{O}^z_e(k))^\dagger\mathcal{O}^z_e(k)\bigr\rangle_{V_{\underline{0}}}=\bigl\langle (\mathcal{O}^y_e(k))^\dagger\mathcal{O}^y_e(k)\bigr\rangle_{V_{\underline{0}}}=\bigl\langle (\mathcal{O}^x_e(k))^\dagger\mathcal{O}^x_e(k)\bigr\rangle_{V_{\underline{0}}}=\frac{1}{3}\bigl\langle \bcal{O}^\dagger_e(k)\cdot \bcal{O}_e(k)\bigr\rangle_{V_{\underline{0}}} ~,
\end{align}
where $\bcal{O}_e(k):=(\mathcal{O}_e^x(k),\mathcal{O}_e^y(k),\mathcal{O}_e^z(k))$ is the vectorized plane-wave magnetization. For the case of staggered magnetization, we have
\begin{align}\label{eqn:O2V0}
\bigl\langle\bcal{O}_e^2(\pi)\bigr\rangle_{V_{\underline{0}}}=\bigl\langle\bs{M}_A^2\bigr\rangle_{V_{\underline{0}}}+\bigl\langle\bs{M}_B^2\bigr\rangle_{V_{\underline{0}}}-2\bigl\langle\bs{M}_A\cdot\bs{M}_B\bigr\rangle_{V_{\underline{0}}}=2\bigl\langle\bs{M}_A^2\bigr\rangle_{V_{\underline{0}}}+2\bigl\langle\bs{M}_B^2\bigr\rangle_{V_{\underline{0}}}~,
\end{align}
where we have used $\bs{M}_A +\bs{M}_B=\mathbf{0}$ satisfied by $SU(2)$ singlets. It is now straightforward to maximize $\bigl\langle\bcal{O}^2_e(\pi)\bigr\rangle_{V_{\underline{0}}}$, as the RHS of Eqn.\,\eqref{eqn:O2V0} contains only $SU(2)$ Casimirs. In particular, the maximal value is realized when both sub-lattices $A$ and $B$ carry maximal spin, i.e. they are both in the spin-$\frac{Ls}{2}$ representation where $s$ denotes the single-site spin, namely $s=1/2$ for a spin-$1/2$ chain and $s=1$ for a spin-$1$ chain. The maximizing state for the total system is then in the representation $\underline{0}\subset \underline{\frac{Ls}{2}}_A\otimes \underline{\frac{Ls}{2}}_B$. Consequently, the maximal QFI for the staggered magnetization is given by
\begin{align}
F_Q^{L,\text{max}}(|\psi\rangle,\mathcal{O}^z_e(\pi))\big|_{V_{\underline{0}}}=4 \bigl \langle \left(\mathcal{O}^z_e(\pi)\right)^2\bigr\rangle\big|_{V_{0}}^{\text{max}}=4\times \frac{4}{3}\times\frac{Ls}{2}\left(\frac{Ls}{2}+1\right)=\frac{4}{3}Ls (Ls+2)~,
\end{align}
giving $L(L+4)/3$ for singlets supported on a spin-$1/2$ chain. The derivations above still hold when the $L$-site entangled block is embedded into a much larger $N_T$-site chain in a non-consecutive manner, namely different sites in the size-$L$ block don't have to be adjacent to each other. In that setup, $\bs{M}_A$ and $\bs{M}_B$ correspond to the spin supported on the odd and even sub-lattices of the whole chain. To form a singlet, we must have $\bs{M}_A^2=\bs{M}_B^2=j(j+1)$, where $j\leq Ls/2$, and the above upper bound holds. 

Similarly, at $k=\pi/2$ and with $L$ divisible by 4, the QFI can also be expressed solely in terms of $SU(2)$ Casimirs. In this case, there are 4 sub-lattices $A, B, C$ and $D$ where the single-site magnetization operator picks up the coefficient $ \text{i}, -1, -\text{i}, 1$ respectively. Denote the vectorized total magnetization within each sub-lattice as $\bs{M}_{A,B,C,D}$, we then have
\begin{align}
\bigl\langle \bcal{O}_e^\dagger(\pi/2) \cdot   \bcal{O}_e(\pi/2)\bigr\rangle_{V_{\underline{0}}} =& \bigl\langle\left(\bs{M}_A-\bs{M}_C\right)^2\bigr\rangle_{V_{\underline{0}}} +\bigl\langle\left(\bs{M}_B-\bs{M}_D\right)^2\bigr\rangle_{V_{\underline{0}}}~\notag \\
=& 2\left(\bigl\langle\bs{M}_A^2\bigr\rangle_{V_{\underline{0}}}+\bigl\langle\bs{M}_B^2\bigr\rangle_{V_{\underline{0}}}+\bigl\langle\bs{M}_C^2\bigr\rangle_{V_{\underline{0}}}+\bigl\langle\bs{M}_D^2\bigr\rangle_{V_{\underline{0}}} - \bigl\langle\bs{M}_{AC}^2\bigr\rangle_{V_{\underline{0}}} \right) ~,
\end{align}
where $\bs{M}_{AC} : =\bs{M}_A + \bs{M}_C = -\bs{M}_B - \bs{M}_D$. The maximizing state is achieved by maximizing the spin on each of the sub-lattices $A,B,C$ and $D$ while forming a singlet on both the sub-lattice $A\cup C$ and $B\cup D$, namely by taking the tensor product of the singlet $\underline{0}_{AC}\subset \underline{\frac{Ls}{4}}_A\otimes \underline{\frac{Ls}{4}}_C$ supported on the sub-lattices $A$ and $C$, and the singlet $\underline{0}_{BD}\subset \underline{\frac{Ls}{4}}_B\otimes \underline{\frac{Ls}{4}}_D$ supported on the sub-lattices $B$ and $D$. The maximal QFI is then given by
\begin{align}
F_Q^{L,\text{max}}(|\psi\rangle,\mathcal{O}^z_e(\pi/2))\big|_{V_{\underline{0}}}=4\times \frac{8}{3} \times\frac{Ls}{4}\left(\frac{Ls}{4}+1\right)=\frac{2}{3}Ls(Ls+4)~,
\end{align}
which gives $L(L+8)/6$ for singlet states on a spin-$1/2$ chain.

\subsection{QFI bound for $SU(2)$-invariant states from Young Tableaux}\label{sec:SMYoungTableau}

In this section, we describe the calculation of maximal QFI for the plane-wave witness operator $\mathcal{O}^z_e(k)$ at a generic wave vector, using the presentation of $SU(2)$ singlet states supported on $L$ (even) spin-$1/2$ sites in terms of Young Tableaux of the shape $(L/2, L/2)$. 

The $SU(2)$-invariance of the singlet pure state immediately yields
\begin{equation}{\label{eqn:QFIYT}}
F_Q(|\psi\rangle,\mathcal{O}^z_e(k))\big|_{|\psi\rangle\in V_{\underline{0}}}=\frac{4}{3}\bigl\langle \bcal{O}_e^\dagger(k)\cdot \bcal{O}_e(k)\bigr\rangle_{|\psi\rangle\in V_{\underline{0}}}~,
\end{equation}
where $\bcal{O}_e(k)$ is the vectorized plane-wave modulated witness operator. Expanding this extensive-local operator, we obtain
\begin{align}\label{eqn:QFIspinJ}
F_Q(|\psi\rangle\in V_{\underline{0}},\mathcal{O}^z_e(k)) =&\frac{4}{3}\bigg( \frac{3}{4}L-\frac{1}{2}\sum\limits_{1\leq i<j\leq L}\text{cos}(k(i-j))\bigg)\notag\\
+& \frac{4}{3}\sum\limits_{1\leq i<j\leq L}\text{cos}(k(i-j))\langle \mathcal{P}_{i,j}\rangle_\psi~.
\end{align}
Above we have used the fact that $\vec{S}_i\cdot\vec{S}_j = \frac{1}{2}\mathcal{P}_{i,j}-\frac{1}{4}\mathbbm{1}$ for spin-$1/2$ systems, where $\mathcal{P}_{i,j}$ denotes the swap operation on site-$i$ and site-$j$. Our task now is to find the representation of $\mathcal{P}_{i,j}$ on the space $V_{\underline{0}}$.

The first step is to pick up a convenient basis for $V_{\underline{0}}$. Recall the Schur-Weyl duality which in particular states that
\begin{align}
\left(\mathbb{C}^2\right)^{\otimes L} = \bigoplus_{J} R_{\underline{J}}\otimes V_{\underline{J}}~,
\end{align}
where $R_{\underline{J}}$ is the spin-$J$ irreducible representation of $SU(2)$, and the multiplicity space $V_{\underline{J}}$ (the space of spin-$J$ states) carries an irreducible representation of the symmetric group $S_L$. We will use the standard Young Tableau basis $\{|T_l\rangle\}$ for $V_{\underline{0}}$, where each basis state $|T_l\rangle$ is labeled by a Young Tableau of the shape $(L/2, L/2)$. Equivalently, each $|T_l\rangle$ corresponds to a string of U's and D's where U and D label the first and the second row of the Young Tableau respectively. Moreover, at each position of the string, the number of U's before this position must not be smaller than the number of D's before this position. Concretely, for the case of $L=6$ and $J=0$, there are five basis states of $V_{\underline{0}}$ given by
\begin{align}
&|T_1\rangle = UUUDDD~, ~|T_2\rangle = UUDUDD~,~ |T_3\rangle = UUDDUD~,\notag\\
&|T_4\rangle = UDUUDD~,~ |T_5\rangle = UDUDUD~.
\end{align}

To describe the action of $\mathcal{P}_{i,j}$ on $V_{\underline{0}}$ in the basis $\{|T_l\rangle\}$, it is sufficient to consider the action of the nearest-neighbor swap $\mathcal{P}_{i,i+1}$, as $\mathcal{P}_{i,j}$ can be written as a product of nearest neighbor swaps:
\begin{align}
\mathcal{P}_{i,j}=\mathcal{P}_{i,i+1}\mathcal{P}_{i+1,i+2}\dots\mathcal{P}_{j-2,j-1}\mathcal{P}_{j-1,j}\mathcal{P}_{j-2,j-1}\dots\mathcal{P}_{i+1,i+2} \mathcal{P}_{i,i+1}~.
\end{align}
The action of the nearest-neighbor swap $\mathcal{P}_{i,i+1}$ on a basis state $|T\rangle$ is given as follows:
\begin{itemize}
\item If the $i$-th entry and the $(i+1)$-th entry of the state $|T\rangle$ are both U or both D, then $\mathcal{P}_{i,i+1}|T\rangle =|T\rangle$.
\item If the $i$-th entry and the $(i+1)$-th entry of the state $|T\rangle$ are different, and the number of U's before the $i$-th entry is equal to the number of D's before the $i$-th entry, then we have $\mathcal{P}_{i,i+1}|T\rangle =-|T\rangle$.
\item For the remaining case, it is straightforward to see that swapping the $i$-th and the $(i+1)$-th entry of $|T\rangle$ would produce another Young Tableau basis state $|T'\rangle$. The action of $\mathcal{P}_{i,i+1}$ is a orthogonal transformation in the two-dimensional space spanned by $|T\rangle$ and $|T'\rangle$. Concretely,
\begin{align}
\mathcal{P}_{i,i+1}|T\rangle=\frac{1}{d}|T\rangle +\sqrt{1-\frac{1}{d^2}}|T'\rangle~,~\mathcal{P}_{i,i+1}|T'\rangle=\sqrt{1-\frac{1}{d^2}}|T\rangle - \frac{1}{d}|T'\rangle~.
\end{align}
The parameter $d$ is determined using the following rules. Let us denote the number of U's before the $i$-th entry as $c_U$, and  the the number of D's before the $i$-th entry as $c_D$. If the $i$-th entry is U, then $d=c_D - c_U -1$, otherwise $d=c_U - c_D +1$. 
\end{itemize}
For the example of $SU(2)$ singlet states supported on a $6$-site block, each swap operator $\mathcal{P}_{i,j}$ is given by a $5\times 5$ matrix in the Young Tableau basis $\{|T_1\rangle,|T_2\rangle,|T_3\rangle,|T_4\rangle,|T_5\rangle \}$. In particular, the nearest-neighbor swaps are represented by the following matrices:
\begin{align*}
\mathcal{P}_{1,2}&=\begin{pmatrix}
1 &0 & 0 & 0 & 0\\
0 & 1 & 0 & 0 & 0\\
0 & 0 & 1 & 0& 0\\
0 & 0 & 0& -1& 0\\
0 & 0 & 0& 0& -1
\end{pmatrix}~,~ \mathcal{P}_{2,3}=\begin{pmatrix}
1 &0 & 0 & 0 & 0\\
0 & -\frac{1}{2} & 0 & \frac{\sqrt{3}}{2} & 0\\
0 & 0 & -\frac{1}{2} & 0& \frac{\sqrt{3}}{2}\\
0 & \frac{\sqrt{3}}{2} & 0& \frac{1}{2}& 0\\
0 & 0 & \frac{\sqrt{3}}{2}& 0& \frac{1}{2}
\end{pmatrix}~,~\mathcal{P}_{3,4}=\begin{pmatrix}
-\frac{1}{3} &\frac{\sqrt{8}}{3} & 0 & 0 & 0\\
\frac{\sqrt{8}}{3}& \frac{1}{3} & 0 & 0 & 0\\
0 & 0 & 1 & 0& 0\\
0 & 0 & 0& 1& 0\\
0 & 0 & 0& 0& -1
\end{pmatrix}\\
\mathcal{P}_{4,5}&=\begin{pmatrix}
1 &0 & 0 & 0 & 0\\
0 & -\frac{1}{2} & \frac{\sqrt{3}}{2}& 0 & 0\\
0 & \frac{\sqrt{3}}{2} & \frac{1}{2} & 0& 0\\
0 & 0 & 0& -\frac{1}{2}& \frac{\sqrt{3}}{2}\\
0 & 0 & 0& \frac{\sqrt{3}}{2}& \frac{1}{2}
\end{pmatrix}~,~ \mathcal{P}_{5,6}=\begin{pmatrix}
1 &0 & 0 & 0 & 0\\
0 & 1 & 0 & 0 & 0\\
0 & 0 & -1 & 0& 0\\
0 & 0 & 0& 1& 0\\
0 & 0 & 0& 0& -1
\end{pmatrix}~.
\end{align*}
Once we have expressed the swap operators $\mathcal{P}_{i,j}$ as matrices in the Young Tableau basis for $V_{\underline{0}}$, the QFI for $\mathcal{O}_e^z(k)$ on $SU(2)$ singlet states corresponds to the eigenvalues of the matrix of the size $\text{dim}(V_{\underline{0}})\times \text{dim}(V_{\underline{0}})$ from Eq.\eqref{eqn:QFIspinJ}. The maximal QFI is then given by the largest eigenvalue of this matrix.

\insfigjpg{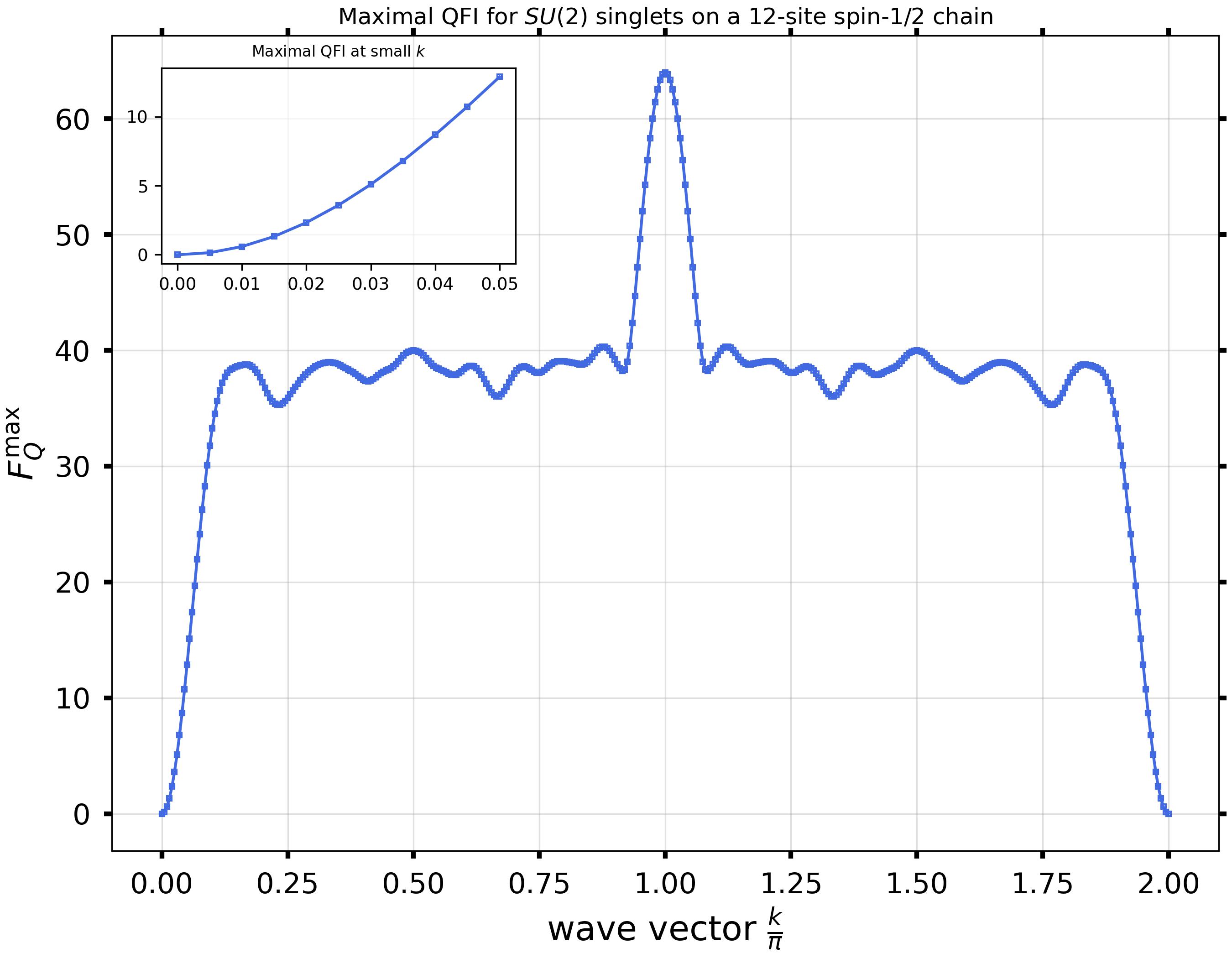}{0.5}{The maximal QFI of $\mathcal{O}^z_e(k)$ for $SU(2)$ singlet pure states on a 12-site spin-$1/2$ chain.}

As a demonstration of this method, in Figure \ref{fig:QFImax_exp_L_12SU2_INSET} we plotted the maximal QFI of $\mathcal{O}^z_e(k)$ for pure-state $SU(2)$ singlet states supported on a $12$-site chain. The maxima at $k=\pi/2$ and $k=\pi$,
\begin{equation}
F_Q^{L,\text{max}}(|\psi\rangle,\mathcal{O}^z_e(\pi))\big|_{V_{\underline{0}}}=\frac{L(L+4)}{3}=64~,~ F_Q^{L,\text{max}}(|\psi\rangle,\mathcal{O}^z_e(\pi/2))\big|_{V_{\underline{0}}}=\frac{L(L+8)}{6}=40~,
\end{equation}
agrees with the results from spin-block analysis. At small $k$, the maximal QFI grows quadratically in $k$, 
\begin{equation}
F_Q^{L,\text{max}}(|\psi\rangle,\mathcal{O}^z_e(k))\big|_{V_{\underline{0}}} = c_2(L) k^2 +O (L^6k^4)~, ~ k\ll 1/L~,
\end{equation}
where the quadratic coefficient scales as $L^4$ at the leading order in $L$,
\begin{equation}
c_2(L)=\frac{1}{48}L^4\left(1+O(L^{-1})\right)~.
\end{equation}

\subsection{QFI bound for $SU(2)$-invariant mixed-states}\label{sec:SMSU2mixed}

In this section, we work out an upper-bound of QFI for $SU(2)$-invariant mixed-states. Consider a mixed-state $\rho$ commuting with every $SU(2)$ symmetry generator, and write $\rho$ as a ensemble of pure-states consisting of entangled blocks, where the ensemble is chosen such that the entanglement depth is minimal. Concretely we have
\begin{equation}
\rho =\sum\limits_\nu w_\nu |\psi_\nu\rangle \langle\psi_\nu|~,
\end{equation}
where $|\psi_\nu\rangle$ admits the following structure,
\begin{equation}
|\psi_\nu\rangle =\bigotimes_b |\psi_{\nu,b}\rangle~,
\end{equation}
with each entangled block supported on at most $L$ sites. Unlike the pure-state case, even though the mixed-state $\rho$ itself is $SU(2)$-invariant, each $|\psi_\nu\rangle$ within the mixed-state ensemble doesn't need to carry a definite $SU(2)$ spin. 

The witness operator is 
\begin{equation}
\mathcal{O}_e^z(k):=\sum\limits_j \text{e}^{\text{i}k x_j} S_j^z=\mathcal{O}_c^z(k)+\text{i}\mathcal{O}_s^z(k)~,~ \mathcal{O}_c^z(k):=\sum\limits_j\text{cos}(kx_j) S_j^z~,~\mathcal{O}_s^z(k):=\sum\limits_j\text{sin}(kx_j) S_j^z~,
\end{equation}
where $x_j$ denotes the embedding of the $j$-th site of the block into the whole 1d chain. The QFI for $\mathcal{O}^z_e(k)$ is defined as 
\begin{equation}
F_Q(\rho,\mathcal{O}^z_e(k)):= F_Q(\rho,\mathcal{O}^z_c(k)) + F_Q(\rho,\mathcal{O}^z_s(k))~.
\end{equation}

We will first consider the case of $k=\pi$. The $SU(2)$-invariance of $\rho$ enforces
\begin{equation}
F_Q(\rho,\mathcal{O}^z_e(k))=F_Q(\rho,\mathcal{O}^y_e(k))=F_Q(\rho,\mathcal{O}^x_e(k))~.
\end{equation}
Therefore
\begin{equation}
F_Q(\rho,\mathcal{O}^z_e(\pi))=\frac{1}{3}\sum\limits_{\alpha=x,y,z}F_Q(\rho,\mathcal{O}^\alpha_e(\pi))\leq \frac{1}{3}\sum_{\nu,\alpha} w_\nu F_Q(|\psi_\nu\rangle,\mathcal{O}_e^\alpha(\pi))\leq \frac{4}{3}\sum_{\nu,b}w_\nu \langle\psi_{\nu,b}|\bcal{O}^2_e(\pi)|\psi_{\nu,b}\rangle,
\end{equation}
where we have used the convexity of QFI and the expression for pure-state QFI for $\mathcal{O}^\alpha_e(\pi)$ as in Eqn. \eqref{eqn:QFIpurestate}. The next step is to maximize $\langle\psi_{\nu,b}|\bcal{O}^2_e(\pi)|\psi_{\nu,b}\rangle$ for an entangled block of size $l\leq L$, where the entanged sites are not necessarily consecutive. Similar to Eqn.\,\eqref{eqn:O2V0}, 
\begin{equation}
\bcal{O}_e^2(\pi) = 2 \bs{M}_A^2 + 2\bs{M}_{B}^2 -\bs{M}^2~,
\end{equation}
where $A$ and $B$ denote the odd and even sub-lattices of the whole chain. Consider a spin eigenstate in the block Hilbert space, where the spin on the odd (even) sub-lattice is denoted as $s_A$ ($s_B$) and the total spin on the block is denoted as $s_l$. We have \begin{align}
\langle s_A,s_B,s_l|\bcal{O}^2_e(\pi)|s_A,s_B,s_l\rangle &=2s_A(s_A+1)+2s_B(s_B+1)-s_l(s_l+1)\\
&= (s_A+s_B)^2+2(s_A+s_B)+(s_A-s_B)^2-s_l^2-s_l\\
&\leq (s_A+s_B)^2+2(s_A+s_B)\leq \frac{l(l+4)}{4}~,
\end{align}
where we have used $s_l\geq |s_A-s_B|$ and $s_A+s_B\leq l/2$. Moreover, the RHS of the inequality only depends on the block size $l$ regardless of the chosen spin eigenstate, we then have the operator inequality $\bcal{O}_e^2(\pi)\leq  \frac{l(l+4) }{4}\mathbf{I}$ on the block Hilbert space. Putting these ingredients together,
\begin{equation}
F_Q(\rho,\mathcal{O}^z_e(\pi))\leq \frac{1}{3}\sum_{\nu,b}w_\nu l_{\nu,b}(l_{\nu,b}+4)\leq \frac{1}{3}(L+4)\sum_{\nu,b}w_{\nu}l_{\nu,b}=\frac{1}{3}(L+4)N_T~.
\end{equation}
In other words, the upper bound on the QFI density at $k=\pi$ is given by $(L+4)/3$, regardless of whether the entangled blocks are consecutive or not. 

Next we consider the more general set up of arbitrary wave vector, where we impose an additional constraint that the entangled blocks are consecutive. The QFI upper bound needs some additional input, readily measurable in experiments, which quantifies the spin fluctuation. Here we choose this input to be given by the density of the total magnetization variance, denoted as $\kappa$ and given by
\begin{equation}
\kappa := \frac{\text{Var}_{\rho} (M^z)}{N_T}~,
\end{equation}
where $M^z:=\sum_j S_j^z$. In particular, for a thermal Gibbs state at temperature $T$, $\kappa$ can be obtained from the magnetic susceptibility $\chi_h$, 
\begin{equation}
\kappa= k_B T \chi_h ~, ~ \chi_h:=\frac{1}{N_T} \frac{\partial \langle M^z\rangle_{\rho_T}}{\partial h}~,
\end{equation}
where $-h$ is the coupling to the total magnetization $M^z$ in the system Hamiltonian.

In the following, we will construct an upper bound $\barcal{B}^{\text{SU(2)}}_{N_T,L}(k|\kappa)$ for the QFI density $f_Q(k)$ of $SU(2)$-invariant mixed-states with consecutive entanglement depth being at most $L$, which satisfies the following two properties:
\begin{itemize}
\item (P1): $\barcal{B}^{\text{SU(2)}}_{N_T,L}(k|\kappa)$ vanishes at $k=0$.

\item (P2): When the density of the magnetization variance $\kappa=0$, $\barcal{B}^{\text{SU(2)}}_{N_T,L}(k|\kappa)$ reduces to $\mathcal{B}_{N_T,L}^{\text{SU(2)}}(k|\underline{0})$, the maximal QFI density for consecutive $L$-partite $SU(2)$ singlet pure states supported on a chain with $N_T$ sites.
\end{itemize}

First of all, notice that in the computation of QFI we have the degree of freedom to perform a global shift of the witness operators $\mathcal{O}^{x,y,z}_e(k)$, where the shift is generated by the corresponding global $SU(2)$ spin operator $M^{x,y,z}:=\sum_j S_j^{x,y,z}$. In fact, since $[\rho, M^{x,y,z}]=0$, adding a real multiple of $M^{x,y,z}$ will not change the QFI for witness operators $\mathcal{O}_{c,s}^{x,y,z}(k)$. Denoting $\eta = \eta_c +\text{i} \eta_s$ where $\eta_{c,s}$ parametrizes the shifts in $\mathcal{O}_{c,s}^{x,y,z}(k)$ respectively, we then have
\begin{equation}
F_Q(\rho, \mathcal{O}_e^{x,y,z}(k)) = F_Q(\rho, \mathcal{O}_e^{x,y,z}(k) - \eta M^{x,y,z})~, ~\forall \eta \in \mathbb{C} ~.
\end{equation}
Given a pure state $|\psi\rangle$, let us define the following ``vectorized" complex variance:
\begin{equation}
V(|\psi\rangle,k;\eta):=\langle\psi|\bcal{O}'^\dagger_e(k;\eta)\cdot\bcal{O}'_e(k;\eta)|\psi\rangle-|\langle \psi|\bcal{O}'_e(k;\eta)|\psi\rangle|^2~,
\end{equation}
where $\bcal{O}'_e(k;\eta):=(\mathcal{O}_e^x(k)-\eta M^x,\mathcal{O}_e^y(k)-\eta M^y,\mathcal{O}_e^z(k)-\eta M^z)$. The convexity of QFI together with the $SU(2)$-invariance of $\rho$ then implies
\begin{equation}
F_Q(\rho,\mathcal{O}_e^z(k))\leq \frac{4}{3}\sum_\nu w_\nu V(|\psi_\nu\rangle,k;\eta)=\frac{4}{3}\sum_{\nu,b} w_\nu V(|\psi_{\nu,b}\rangle,k;\eta)~.
\end{equation}
Our goal now is to first maximize the RHS of the above equation given any fixed $\eta$ and under the constraint coming from fluctuations of the $SU(2)$ spin, then take the infimum over $\eta\in\mathbb{C}$.

Given $\bs{M}:=(M^x,M^y, M^z)$ as the $SU(2)$ spin for the corresponding system, we define the following spin variance for a pure state $|\psi\rangle$ as
\begin{equation}
W(|\psi\rangle):= \langle\psi|\bs{M}^2|\psi\rangle -|\langle\psi|\bs{M}|\psi\rangle|^2~.
\end{equation}
Given a mixed-state $\rho=\sum_\nu w_\nu|\psi_\nu\rangle\langle\psi_\nu|$ where each $|\psi_\nu\rangle=\otimes_b|\psi_{\nu,b}\rangle$, we then have
\begin{equation}
\langle \bs{M}^2\rangle_\rho = \sum\limits_{\nu}w_\nu \langle \psi_\nu|\bs{M}^2|\psi_\nu\rangle =\sum_{\nu}w_\nu\left(\sum\limits_b W(|\psi_{\nu,b}\rangle)+|\langle\psi_\nu|\bs{M}|\psi_\nu\rangle|^2\right)\geq \sum\limits_{\nu,b}w_\nu W(|\psi_{\nu,b}\rangle)~.
\end{equation}
Furthermore, for $SU(2)$-invariant mixed-states $\rho$, $\langle \bs{M}^2\rangle_\rho$ can be expressed in terms of the variance density for the total magnetization $\kappa$, which can be estimated for Gibbs states given a particular temperature and material. Concretely, we have
\begin{equation}
\langle \bs{M}^2\rangle_\rho = 3\langle \left(M^z\right)^2\rangle_\rho = 3 \text{Var}_\rho (M^z) =3N_T \kappa~,
\end{equation}
where we have used $\langle \left(M^x\right)^2\rangle_\rho=\langle \left(M^y\right)^2\rangle_\rho=\langle \left(M^z\right)^2\rangle_\rho$ and $\langle M^{x,y,z}\rangle_\rho =0$. 

The optimization problem then becomes finding 
\begin{equation}
\frac{4}{3}\underset{\eta\in\mathbb{C}}{\text{inf}}\left[\underset{\{w_\nu, |\psi_{\nu,b}\rangle \}}{\text{max}}\sum\limits_{\nu,b}w_\nu V(|\psi_{\nu,b}\rangle,k;\eta)\right]~,
\end{equation}
under the constraint that
\begin{equation}
\sum\limits_{\nu,b} w_\nu W(|\psi_{\nu,b}\rangle)\leq 3 N_T \kappa~.
\end{equation}
We can also formulate this in a dual scheme using a Lagrange multiplier. Denoting
\begin{equation}
G'_{j_0,l}(k;\eta\in\mathbb{C},\gamma\in\mathbb{R}_{\geq 0}):=\underset{\{|\psi_{j_0,l}\rangle\}}{\text{max}}\left(V(|\psi_{j_0,l}\rangle,k;\eta)-\gamma W(|\psi_{j_0,l}\rangle)\right)~,
\end{equation}
where the maximization is performed over pure states $|\psi_{j_0,l}\rangle$ over a block starting at site-$j_0$ and consisting of consecutive $l$ sites. Further maximizing over the block starting site $j_0$, we obtain
\begin{equation}
G_l(k;\eta\in\mathbb{C},\gamma\in\mathbb{R}_{\geq 0}):=\underset{j_0} {\text{max}}~G'_{j_0,l}(k;\eta\in\mathbb{C},\gamma\in\mathbb{R}_{\geq 0})~.
\end{equation}
In terms of the QFI density, the upper-bound for a $SU(2)$-invariant mixed-state $\rho$ with consecutive entanglement depth at most $L$ is given by
\begin{equation}
f_Q(k)\leq \barcal{B}^{\text{SU(2)}}_{N_T,L}(k|\kappa):=\frac{4}
{3}\underset{\eta\in\mathbb{C},\gamma\in\mathbb{R}_{\geq 0}}
{\text{inf}}\left(\underset{l\leq L}{\text{max}}\frac{G_l(k;\eta,\gamma)}{l}+3\gamma\kappa\right).
\end{equation}

The upper-bound $\barcal{B}^{\text{SU(2)}}_{N_T,L}(k|\kappa)$ satisfies properties (P1) and (P2). Concretely, as $k\to 0$, the optimal common-shift parameter choice is $\eta=1$ and the witness operator $\bcal{O}'_e$ vanishes. Additionally, the optimal choice for the Lagrange multiplier $\gamma$ is $\gamma=0$. This enforces $\barcal{B}^{\text{SU(2)}}_{N_T,L}(k=0|\kappa)$=0, as stated in property (P1). When the magnetization variance density $\kappa$ vanishes, we have the spin variance $W(|\psi_{\nu,b}\rangle)=0$ for all the pure states supported on a block. The $SU(2)$ symmetry enforces $|\psi_{\nu,b}\rangle$ to be in the singlet representation. Additionally, the shift by $-\eta \bs{M}$ acts trivially on a $SU(2)$ singlet. Therefore in this case $\barcal{B}^{\text{SU(2)}}_{N_T,L}(k|\kappa=0)$ reduces to $\mathcal{B}^{\text{SU(2)}}_{N_T,L}(k|\underline{0})$, namely the maximal QFI density for consecutive $L$-partite $SU(2)$ singlet pure states. Moreover, when $\kappa=0$, we also take into account the finite-size partition constraints, using dynamic programming to maximize the QFI over all possible partitions of the $N_T$-site chain into consecutive singlet blocks of at most even $L$ sites. Therefore property (P2) is satisfied.

We now apply this upper bound to the finite-temperature Gibbs state of an ideal spin-$1/2$ antiferromagnetic Heisenberg model. At zero external magnetic field, for such a model at nearest-neighbor coupling $J=0.21\text{meV}$ and $T=0.25\text{K}$, Ref. \cite{JohnstonPhysRevB.61.9558} obtained $\kappa\sim 0.012$. In Figure \ref{fig:QFIdensitycompare_expK_varm_0.012L_4B_0NT_127T0.25K_SU2INSET}, we plotted the upper bound $\barcal{B}^{\text{SU(2)}}_{N_T,L}(k|\kappa)$ of the QFI density for consecutive-depth $L=4$ $SU(2)$-invariant mixed-states on a chain of $N_T=127$ sites, with $\kappa=0.012$, in comparison with the DMRG simulation of the AF Heisenberg model at $T=0.25$K. Using the standard upper bound $f_Q(k)\leq L$, the DMRG result at $k=\pi$ indicates that the thermal state has at least depth 3. On the other hand, our symmetry-refined mixed-state upper bound at $k=\pi$ certifies that the entanglement depth of the thermal state at $T=0.25$K is at least 5.

\insfigjpg{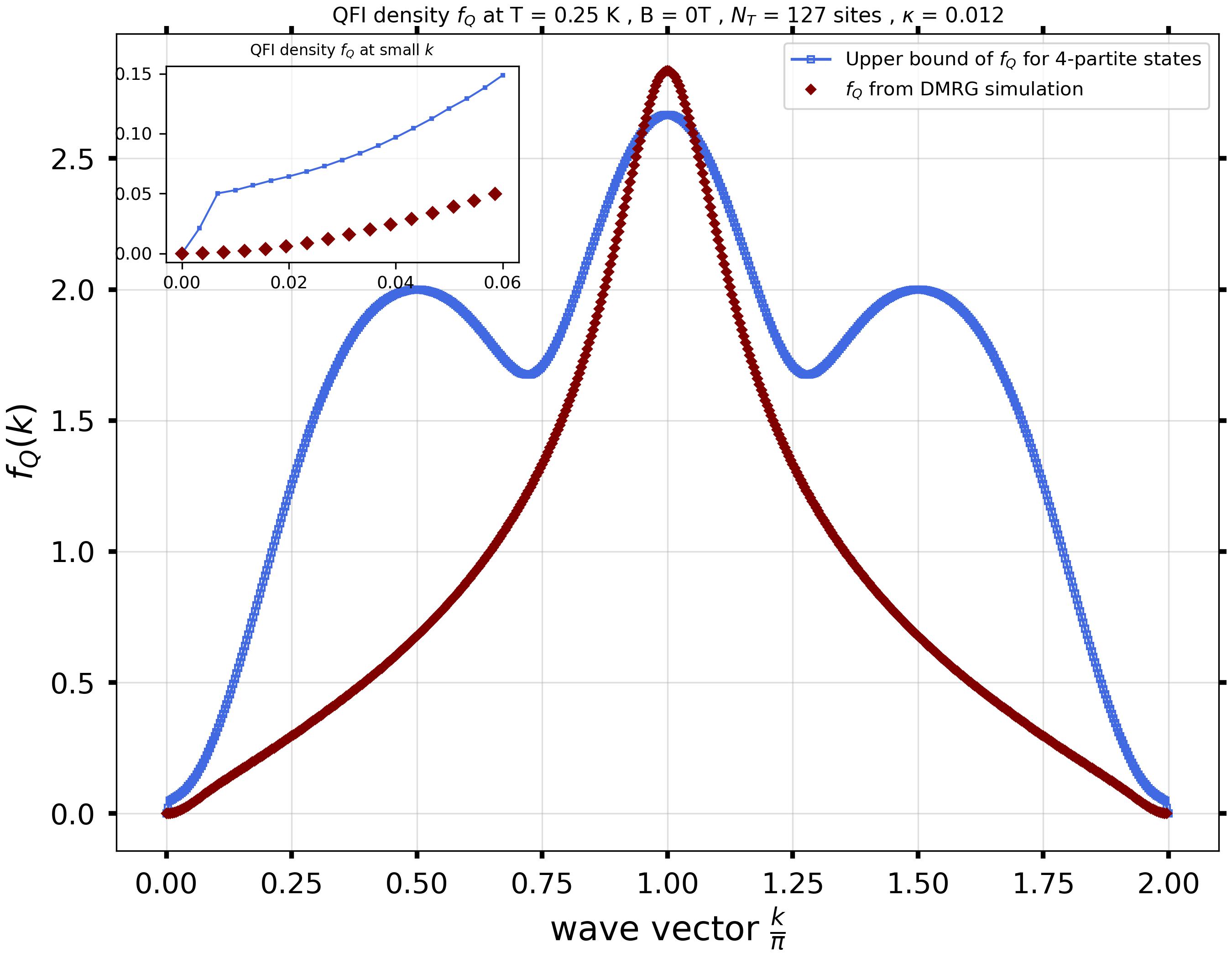}{0.5}{Comparison between the upper bound $\barcal{B}^{\text{SU(2)}}_{N_T=127,L=4}(k|\kappa=0.012)$ for the QFI density $f_Q(k)$ of $SU(2)$-invariant mixed-states, and the DMRG simulation of $f_Q(k)$ for an ideal spin-$1/2$ AF Heisenberg model at $T=0.25$K, where the symmetry-refined upper bound at $k=\pi$ certifies that the thermal state has an entanglement depth of at least 5.
\label{fig:SM-Fig4}}

\FloatBarrier
\subsection{QFI bound for pure states with definite $U(1)$ magnetization charges}\label{sec:SMU1pure}

We now consider the consequences of imposing the $U(1)$ symmetry generated by the total magnetization $M^z = \sum_j S_j^z$. Our goal is then to maximize $F_Q(|\psi\rangle,\mathcal{O}^z_e(k))$ within a fixed magnetization sector labeled by $\text{M}$, where $\text{M}$ is an integer or a half-integer. It is convenient to pick as our computational basis the tensor-product states with respect to $S_j^z$, where $\mathcal{O}^z_e(k)=\sum_j\text{e}^{\text{i}kj}S_j^z$ acts diagonally. We denote the basis as $\{|\psi_l\rangle\}$, and 
\begin{equation}
\mathcal{O}^z_e(k) |\psi_l\rangle =\beta_l|\psi_l\rangle~.
\end{equation}
Then for a generic state $|\psi\rangle =\sum_l \alpha_l|\psi_l\rangle$ within the magnetization sector labeled by M, we have
\begin{equation}
F_Q(|\psi\rangle,\mathcal{O}^z_e(k)) = 4\left(\sum\limits_l p_l |\beta_l|^2 - \left|\sum\limits_l p_l\beta_l\right|^2\right)=4\sum\limits_l p_l|\beta_l - \bar{\beta}|^2~,
\end{equation}
where $p_l:=|\alpha_l|^2$ and $\bar{\beta}:=\sum_l p_l \beta_l$ is the expectation value of $\mathcal{O}^z_e(k)$ on $|\psi\rangle$. The QFI-maximization problem is then translated into the following geometry problem: given a set of points $\{\beta_l\}$ on the complex plane, with an associated probability distribution $\{p_l\}$, what is the probability distribution that maximizes the average squared distance from the points $\beta_l$ to their average location in the complex plane. Drawing the smallest circle which encloses all the points $\{\beta_l\}$, the maximal $F_Q(|\psi\rangle,\mathcal{O}^z_e(k))$ is then $4R^2$ where $R$ is the radius of the smallest enclosing circle. If the points $\{\beta_l\}$ lie on the real axis, which is the case for the cosine-wave and sine-wave modulated magnetization, the maximal QFI is then given by $(\beta_{\text{max}}-\beta_{\text{min}})^2$. For the case of plane-wave modulated magnetization, the eigenvalues $\beta_l$ of $\mathcal{O}^z_e(k)$ form a cloud on the complex plane, as illustrated in Figure \ref{fig:U1eigenvaluecloud_L20} for the case of $k=0.37\pi$ in the magnetization M $=0$ sector of a 20-site spin-$\frac{1}{2}$ chain. To find the smallest enclosing circle, it is sufficient to determine the convex hull of the eigenvalue cloud. The vertices of the convex hull can be found in the following way. There are in total $L$ points on the unit circle representing $\text{e}^{\text{i}kj}$, ordered according to their phases. The extremal points of the eigenvalue cloud correspond to assigning positive (and negative) spins to consecutive points along the unit circle while satisfying the total magnetization constraint. As an example, for spin-$\frac{1}{2}$ chain with even $L$ sites, extremal $\beta_l$ correspond to cases where $L/2 + \text{M}$ ($L/2-\text{M}$) consecutive points on the unit circle are assigned to positive (negative) spins. Depending on the starting point of the consecutive spin assignment, there are then at most $L$ vertices for the convex hull of the eigenvalue cloud. The smallest enclosing circle for the eigenvalue cloud, and consequently the maximal QFI, is then determined from the $L$ vertices for the convex hull.

\insfigjpg{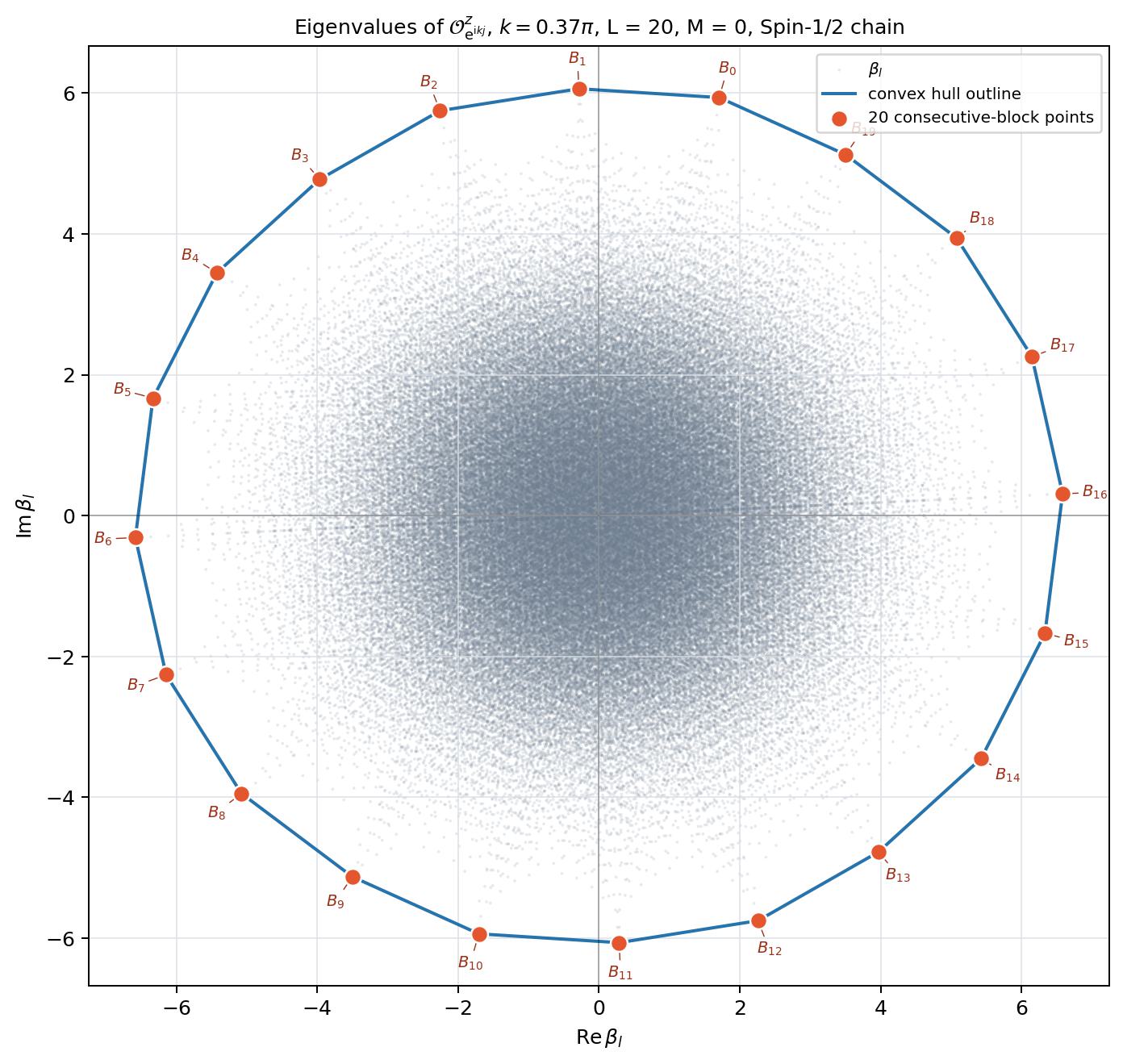}{0.55}{The eigenvalues of the plane-wave modulated magnetization operator $\mathcal{O}^z_e(k)$ at $k=0.37\pi$ for a $20$-site spin-$\frac{1}{2}$ chain in the zero magnetization sector. The 20 vertices $B_i$ for the convex hull of the eigenvalue cloud are labeled in red. Each $B_i$ corresponds to a choice of $\pm$ spin assignment for the points $\text{e}^{\text{i}kj}$ on the unit circle where 10 consecutive points are assigned with $+$ spin and the rest are assigned with $-$ spin.}

\insfigjpg{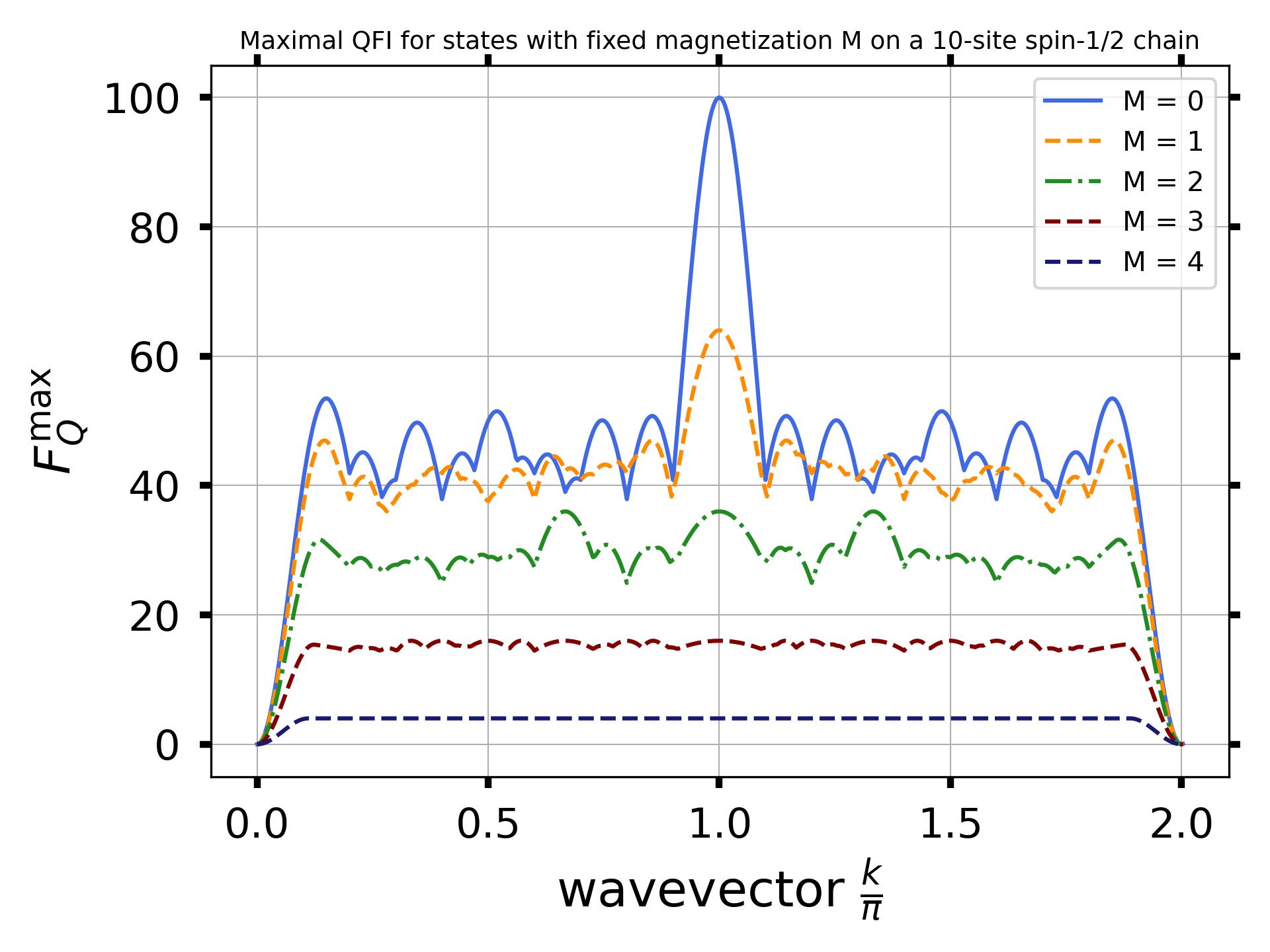}{0.65}{The maximal $F_Q(|\psi\rangle,\mathcal{O}^z_e(k))$ for pure states with a fixed magnetization M supported on a 10-site spin-$\frac{1}{2}$ chain.}

In Figure \ref{fig:QFImax_expK_L10spinhalf} we plotted the maximal QFI for states with various fixed magnetization M on a spin-1/2 chain with $L=10$ sites. As the maximal QFI only depends on $|\text{M}|$, we plotted only the $\text{M}\geq 0$ choices. Notice that, as $|\text{M}|$ increases, the maximal QFI generically decreases while the profile over $k$ gradually flattens. This is a consequence of the decrease in the number of states with the corresponding fixed $|\text{M}|$. As an extreme case, for $|\text{M}|=5$ there is only one possible state namely the tensor-product state with positive(negative) spins on all the 10 sites, consequently the maximal QFI in this case vanishes identically for all $k$-values. For $|\text{M}|=4$ there are 10 computational-basis states distinguished by the location of the spin-down site. Consequently the eigenvalues $\beta_l$ are distributed along a unit circle with a shifted center at $1/2\sum_{j=1}^{10} \text{e}^{\text{i}k j}$. For $k$ sufficiently away from $0$ or $2\pi$, the eigenvalues are spread out more than a semi-circle such that the smallest enclosing circle is exactly this shifted unit circle, and the maximal QFI is $4$ regardless of the concrete value of $k$. Note that this flat behavior (sufficiently away from $0$ or $2\pi$) holds generically for $|\text{M}|=L/2 -1$. 

At the staggered magnetization point $k=\pi$, for the maximal QFI for pure states $|\psi\rangle$ supported on a $L$-site block, we have
\begin{align}
F_Q^{L,\text{max}}(|\psi\rangle,\mathcal{O}^z_e(\pi))\big|_{\text{M}} =\begin{cases}
 \left(L-2|\text{M}|\right)^2~, & \text{spin-}\frac{1}{2}~\text{chain}\\
 4\left(L-|\text{M}|\right)^2~, & \text{spin-}1~\text{chain}
\end{cases}~.
\end{align}
At small values of $k$, $F_Q^{L,\text{max}}(|\psi\rangle,\mathcal{O}^z_e(k))\big|_{\text{M}}$ scales as $k^2$ at the leading order, where the coefficient $c_2$ depends on the magnetization sector labeled by M and the block size $L$. Concretely, 
\begin{equation}
 c_2(L,\text{M})=\begin{cases}
  \left(\frac{L^2}{4}-\text{M}^2\right)^2~,& \text{spin-}\frac{1}{2}~\text{chain}\\   \frac{1}{4}\left(L^2-\text{M}^2-\left((L-\text{M}) ~\text{mod}~2\right)\right)^2~,& \text{spin-}1~\text{chain}
 \end{cases}
\end{equation}

\FloatBarrier
\subsection{QFI bound for $U(1)$-invariant mixed-states}\label{sec:SMU1mixed}

Given a spin-$1/2$ chain with total size $N_T$, the expectation value for magnetization density $\bar{m}:=\langle M^z\rangle_\rho/N_T$, the density of the magnetization variance $\kappa:=\text{Var}_{\rho}(M^z)/N_T$, we now introduce an upper bound $\barcal{B}^{\text{U(1)}}_{N_T,L}(k|\bar{m},\kappa)$ for the QFI density $f_Q(k)$ with respect to the witness operator $\mathcal{O}_e^z(k):=\sum_j \text{e}^{\text{i}kj}S_j^z$, for $U(1)$-invariant mixed-states with at most consecutive entanglement depth $L$. The upper bound $\barcal{B}^{\text{U(1)}}_{N_T,L}(k|\bar{m},\kappa)$ satisfies the following two properties:
\begin{itemize}
\item (P1): $\barcal{B}^{\text{U(1)}}_{N_T,L}(k|\bar{m},\kappa)$ vanishes at $k=0$.

\item (P2): When the density of the magnetization variance $\kappa=0$, $\barcal{B}^{\text{U(1)}}_{N_T,L}(k|\bar{m},\kappa)$ reduces to the maximal QFI density for consecutive $L$-partite pure states with a fixed total $U(1)$ charge $N_T \bar{m}$.
\end{itemize}
In the following, we will first describe an upper bound satisfying the second property, then make a small modification to accommodate the first property. 

Consider a pure state $|\phi_b\rangle$ supported on a consecutive block with size $l\leq L$. Projecting onto the eigenbasis of $M^z$, we have
\begin{equation}
|\phi_b\rangle =\sum_q \sqrt{p_q}|\phi_{b,q}\rangle~, ~ M^z |\phi_{b,q}\rangle = q|\phi_{b,q}\rangle~.
\end{equation}
Because $\mathcal{O}_e^z(k)$ commutes with $M^z$, the QFI for $|\phi_b\rangle$ can be written as
\begin{equation}
F_Q(|\phi_b\rangle,\mathcal{O}^z_e(k))=\sum_q p_q F_Q(|\phi_{b,q}\rangle,\mathcal{O}_e^z(k))+4\text{Var}^{\mathbb{C}}_{\{p_q\}} a_q(k)~,
\end{equation}
where 
\begin{equation}
a_q(k):=\langle \phi_{b,q}|\mathcal{O}_e^z(k)|\phi_{b,q}\rangle~,
\end{equation}
and the complex variance is defined as
\begin{equation}
\text{Var}^{\mathbb{C}}_{\{p_q\}} a_q(k): = \sum_q p_q |a_q(k)|^2 -\bigg|\sum_qp_q a_q(k)\bigg|^2 =\frac{1}{2} \sum_{q_1,q_2}p_{q_1}p_{q_2}|a_{q_1}(k)-a_{q_2}(k)|^2~.  \end{equation}
We will relate this complex variance to $\text{Var}_{\phi_b}(M^z)$, and ultimately to the density of magnetization variance $\kappa$. Recall that
\begin{equation}
\text{Var}_{\phi_b}(M^z) = \sum_q p_q q^2 -\left(\sum_q p_q q\right)^2 = \frac{1}{2}\sum_{q_1,q_2}p_{q_1}p_{q_2}(q_1-q_2)^2~,
\end{equation}
to relate $\text{Var}^{\mathbb{C}}_{\{p_q\}} a_q$ with $\text{Var}_{\phi_b}(M^z)$ we need to take a closer look at the ``charge-slope" for $a_q(k)$ given by $(a_{q_1}(k)-a_{q_2}(k))/(q_1-q_2)$. The computational basis for this problem is specified by strings of spin configurations $|\bs{s},q\rangle:=|s_1,s_2,\dots,s_l\rangle$ carrying $U(1)$ charge $q=\sum_j s_j$. Denoting the eigenvalue of $\mathcal{O}^z_e(k)$ in this computational basis as $z_{\bs{s},q}(k)$, then $a_q(k)$ sits inside the convex hull of the eigenvalue cloud formed by $z_{\bs{s},q}(k)$ for charge sector $q$. The charge-slope is then bounded by the extreme slopes of $z_{\bs{s},q}(k)$ between different charge sectors. Concretely, we define
\begin{equation}
\Gamma_L(k):= \underset{\substack{l\leq L,\\\bs{s}_{1},\bs{s_2}: q_1\neq q_2}}{\text{max}}\frac{|z_{\bs{s_1},q_1}(k)-z_{\bs{s_2},q_2}(k)|^2}{(q_1-q_2)^2}~,
\end{equation}
noticing that such extreme slopes doesn't depend on the location of the block within the total chain. We then have
\begin{equation}
F_Q(|\phi_b\rangle,\mathcal{O}^z_e(k))\leq \sum_q p_q F_Q(|\phi_{b,q}\rangle,\mathcal{O}_e^z(k))+4\Gamma_L(k) \text{Var}_{\phi_b}(M^z)~.
\end{equation}

We now carry this single-block analysis over to a pure state $|\psi_\nu\rangle=\otimes_b |\psi_{\nu,b}\rangle$ as tensor-product of multiple entangled blocks. Projecting every $|\psi_{\nu,b}\rangle$ in the charge eigenbasis, 
\begin{equation}
|\psi_\nu\rangle = \sum_{\bs{q}_\nu=(q_{\nu,b_1},q_{\nu,b_2},...)}\sqrt{\prod_j p_{q_{\nu,b_j}}}~ |\psi_{\nu,q_{b_1}}\rangle\otimes|\psi_{\nu,q_{b_2}}\rangle\otimes \dots~,
\end{equation}
where each tuple $\bs{q}_\nu$ labels the $U(1)$ charges for consecutive blocks with total $U(1)$ charge $\text{M}=\sum_j q_{\nu, b_j}$. Denoting $F_Q^{L,\text{max}}(k|N_T,\text{M})$ as the maximal QFI for pure states with at most consecutive entanglement depth $L$ on a $N_T$-site chain, with a fixed $U(1)$ charge M. We then have
\begin{equation}F_Q(|\psi_\nu\rangle,\mathcal{O}^z_e(k))\leq \sum_{\bs{q}_\nu}\prod_j p_{q_{\nu,b_j}} F_Q^{L,\text{max}}(k|N_T,\text{M}=\sum_j q_{\nu,b_j}) + 4\Gamma_L(k) \text{Var}_{\psi_\nu}(M^z)~.
\end{equation}

Finally we are ready to state the bound for the mixed-state $\rho=\sum_\nu w_\nu |\psi_\nu\rangle\langle\psi_\nu|$ where each $|\psi_\nu\rangle$ has at most consecutive-depth $L$. Consider the probability $p_\text{M}$ of measuring $U(1)$ charge M in the state $\rho$,
\begin{equation}
p_\text{M}=\text{Tr}\left[\rho \Pi_\text{M}\right]=\sum_\nu w_\nu \sum_{\bs{q}_\nu: \sum_jq_{\nu,b_j}=\text{M}}\prod_jp_{q_{\nu,b_j}}~.
\end{equation}
The magnetization density $\bar{m}$ and the variance density $\kappa$ can be expressed in terms of the mean and variance of the probability distribution $p_\text{M}$:
\begin{equation}
\sum_\text{M}p_\text{M} \text{M} = N_T\bar{m}~,~ \sum_\text{M}p_\text{M}(\text{M}-N_T\bar{m})^2 =N_T \kappa.
\end{equation}

The convexity of QFI then yields
\begin{align}
F_Q(\rho,\mathcal{O}^z_e(k))&\leq\sum_\text{M}p_\text{M} F_Q^{L,\text{max}}(k|N_T,\text{M})+4\Gamma_L(k) \sum_\nu w_\nu \text{Var}_{\psi_\nu}(M^z),\notag\\
&\leq \sum_\text{M}p_\text{M} F_Q^{L,\text{max}}(k|N_T,\text{M})+4\Gamma_L(k)N_T\kappa,
\end{align}
where in the second line we have used $\sum_\nu w_\nu \text{Var}_{\psi_\nu}(M^z)\leq \text{Var}_\rho(M^z)$. In terms of the QFI density, we have
\begin{equation}\label{eqn:U1mixedboundPq1}
f_Q(k)\leq \underset{p_\text{M}\in\mathcal{P}_{\bar{m},\kappa}}{\text{max}}\left[\frac{1}{N_T}\sum_\text{M}p_\text{M}F_Q^{L,\text{max}}(k|N_T,\text{M})\right]+4\Gamma_L(k)\kappa~,
\end{equation}
where $\mathcal{P}_{\bar{m},\kappa}$ denotes the set of all probability distributions satisfying the following conditions:
\begin{equation}\label{eqn:U1pqdef}
\mathcal{P}_{\bar{m},\kappa}:=\bigg\{\{p_\text{M}\geq 0\}\bigg|\sum_\text{M}p_\text{M}=1, \sum_\text{M}p_\text{M} \text{M} = N_T\bar{m}~,~ \sum_\text{M}p_\text{M}(\text{M}-N_T\bar{m})^2 =N_T \kappa\bigg\}~.
\end{equation}

In particular, when the variance density $\kappa=0$, such as in the case of zero temperature, $\{p_\text{M}\}$ is given by
\begin{equation}
p_\text{M}=\begin{cases}
1, & \text{M}=N_T\bar{m}~,\\
0, & \text{M}\neq N_T\bar{m}~.
\end{cases}
\end{equation}
Consequently, in this case the upper bound for $f_Q(k)$ reduces to $N_T ^{-1}F_Q^{\text{max}}(k|N_T,L, N_T\bar{m})$, namely the maximal QFI density for the at most consecutive $L$-partite pure states with a fixed $U(1)$ charge $N_T \bar{m}$. So the property (P2) is satisfied. Setting $k=0$, we have $\Gamma_L(k)=1$, and the RHS of Eqn. \eqref{eqn:U1mixedboundPq1} is $4\kappa$ instead of $0$. Therefore property (P1) is not satisfied here.

We can make a small modification to satisfy property (P1). Due to the fact that $\left[\rho, M^z\right]=0$, we have
\begin{equation}
F_Q(\rho, \mathcal{O}^z_e(k))=F_Q(\rho, \mathcal{O}^z_e(k)-\eta M^z) ~, ~ \forall \eta\in\mathbb{C}~.
\end{equation}
Here $\eta=\eta_c+\text{i}\eta_s$, and $-\eta_{c,s}M^z$ corresponds to the shift for the cosine-wave and sine-wave witness operator respectively. The analysis above goes through in a similar fashion, except that we need to redefine $\Gamma_L(k)$. The analogous quantity involving $\eta$ is  
\begin{equation}
\Gamma_{N_T,L}(k;\eta):= \underset{\substack{\text{start site }j_0,\\l\leq L,\\\bs{s}_{1},\bs{s_2}: q_1\neq q_2}}{\text{max}}\Bigg|\frac{z_{j_0,\bs{s_1},q_1}(k)-z_{j_0,\bs{s_2},q_2}(k)}{(q_1-q_2)}-\eta\Bigg|^2~,
\end{equation}
where $z_{j_0,\bs{s},q}(k)$ is the eigenvalue of $\mathcal{O}^z_e(k)$ restricted to the $l$-site block in the computational basis $|\bs{s},q\rangle$, and they depend on the block starting position $j_0$ within the $N_T$-site chain. The upper bound for QFI involves 
\begin{equation}
\Gamma'_{N_T,L}(k):=\underset{\eta\in\mathbb{C}}{\text{inf}}~\Gamma_{N_T,L}(k;\eta)~.
\end{equation}
Concretely, for a $U(1)$-invariant mixed-state $\rho$ with consecutive entanglement depth at most $L$, its QFI density has the following upper bound:
\begin{equation}\label{eqn:U1mixedupperpq}
f_Q(k)\leq \barcal{B}^{\text{U(1)}}_{N_T,L}(k|\bar{m},\kappa):=\underset{p_\text{M}\in\mathcal{P}_{\bar{m},\kappa}}{\text{max}}\left[\frac{1}{N_T}\sum_\text{M}p_\text{M}F_Q^{L,\text{max}}(k|N_T,\text{M})\right]+4\Gamma'_{N_T,L}(k)\kappa~,
\end{equation}
where the maximization is performed for probability distributions $p_\text{M}$ satisfying conditions in Eqn. \eqref{eqn:U1pqdef}. At $k=0$, $\Gamma_{N_T,L}(0;\eta)=|1-\eta|^2$ and $\Gamma'_{N_T,L}(0)=0$ with minimizing $\eta=1$. At the same time, all the fixed-charge bounds $F_Q^{L,\text{max}}(k=0|N_T,\text{M})$ also vanishes. Therefore we have the desired property (P1), namely $\barcal{B}^{\text{U(1)}}_{N_T,L}(k=0|\bar{m},\kappa)=0$. Additionally, when setting $\kappa=0$, the upper bound reduces to $N_T ^{-1}F_Q^{L,\text{max}}(k|N_T,N_T\bar{m})$, satisfying the property (P2).

We will now estimate the value of $\kappa$ with respect to the experimental setup of INS experiment on YbAlO$_3$ at temperature $T=0.5$K, using
\begin{equation}
\kappa = \frac{k_B T}{N_T}\frac{\partial\langle M^z \rangle_{\rho_T}}{\partial h}= \frac{k_B T}{N_T g_{\text{eff}}\mu_B}\frac{\partial\langle M^z \rangle_{\rho_T}}{\partial B} = \frac{k_B T}{ g_{\text{eff}}\mu_B}\frac{\partial\bar{m}}{\partial B}~,
\end{equation}
where the effective g-factor is given by $g_{\text{eff}}=7.6\text{cos}(23.5\pi/180)\sim 6.97$ according to \cite{Wu2019}. Digitization of the $T=0.5$K data for Figure 7a in \cite{Wu2019} gives an estimate of $\kappa \sim 0.003-0.006$ at zero external $B$-field. We remark that, the temperature of 0.5K is below the magnetic ordering transition of YbAlO$_3$, where the effective 1d model becomes the AF Heisenberg model with an effective staggered magnetic field. The $SU(2)$ symmetry of the AF Heisenberg model is explicitly broken to $U(1)$. In the following, we take the upper limit value for $\kappa$ to feed into the mixed-state upper bound.

In Figure \ref{fig:QFIdensitycompare_expK_m_0varm_0.006L_3B_0NT_120T0.5KU1_PqINSET} we plotted the QFI density upper bound for  consecutive at most 3-partite entangled $U(1)$-invariant mixed-states against the measured QFI density at $T=0.5$K and with zero external magnetic field, for a chain of total size $N_T=120$. In particular, the data point at $k=0.05\pi$ exceeds the upper bound, indicating that the thermal state at $T=0.5$K has at least consecutive entanglement depth $4$. We make a few comments on the choice of total system size $N_T$ here. In the INS experiments on YbAlO$_3$, analysis from the concentration of structural defects can infer an average effective 1d chain-segment lengths of hundreds of sites. On the other hand, when $k>\pi/(N_T - L)$ the optimal choice for the common-shift parameter $\eta$ is $\eta=0$, and the upper bound in Eqn. \eqref{eqn:U1mixedupperpq} has minor dependence on $N_T$ from the tiling arrangement of the chain using consecutive blocks of at most $L$ sites. For $L=3$, choosing $N_T=120$ gives an upper bound for the intermediate region of $k\in[0.01\pi,0.6\pi]$ for larger $N_T$ choices. Therefore our conclusion above holds even if the YbAlO$_3$ sample has a much larger $N_T$ value. 

\insfigjpg{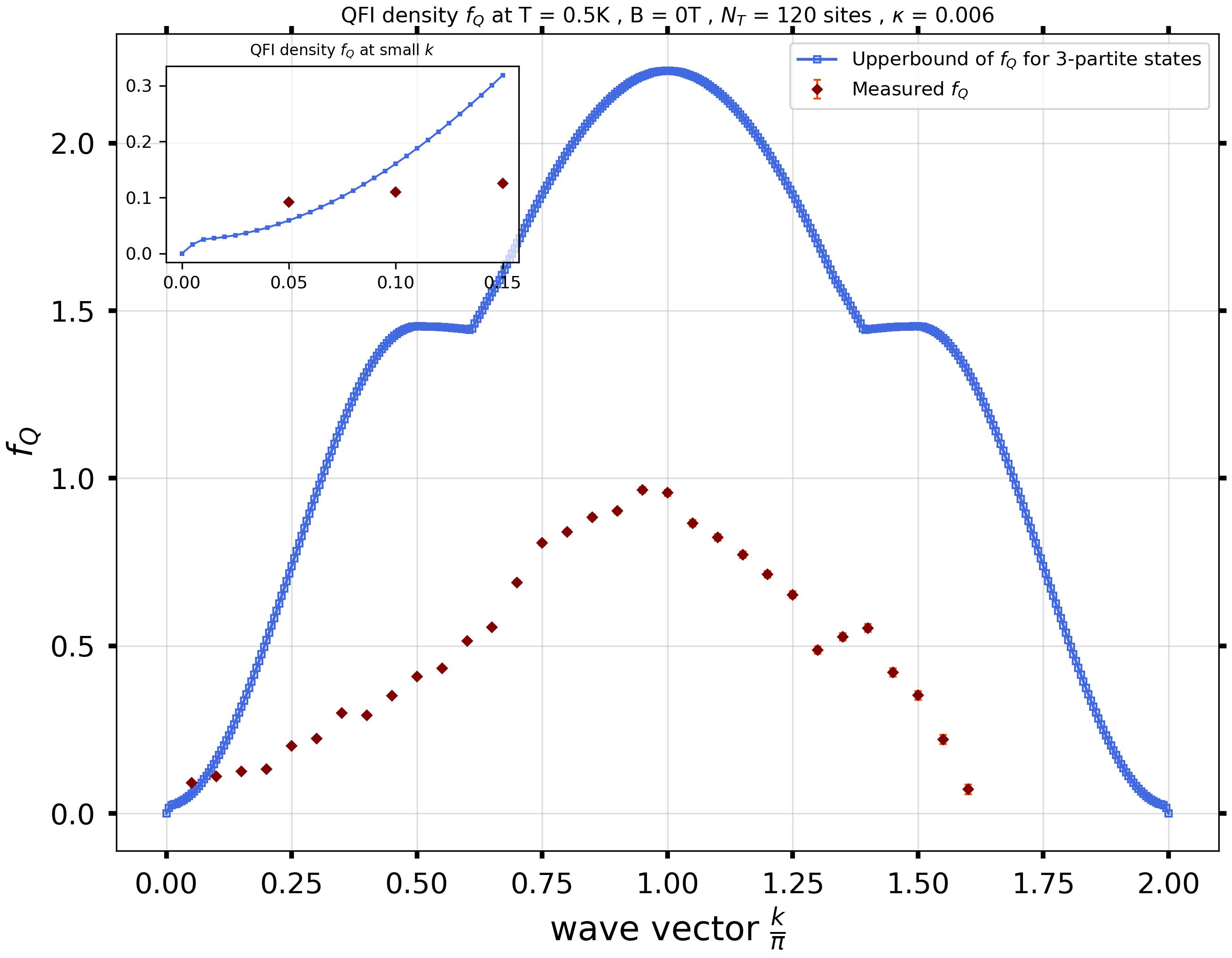}{0.5}{The measured QFI density $f_Q(k)$ at $T=0.5$K and zero external magnetic field, compared with the upper-bound $\mathcal{B}^{\text{U(1)}}_{N_T=120,L=3}(k|\bar{m}=0,\kappa=0.006)$ for $U(1)$-invariant mixed-state with consecutive entanglement depth at most $3$.}

\FloatBarrier

\bibliography{ref}
\end{document}